\documentclass{aa} 
\usepackage{comment}
\usepackage{amsmath}	
\usepackage{amssymb}	
\usepackage{upgreek}
\usepackage{tikz}
\usetikzlibrary{matrix}
\usepackage{graphicx}
\usepackage{bm}
\usepackage{multirow}
\usepackage[varg]{txfonts}
\usepackage{natbib}
\bibpunct{(}{)}{;}{a}{}{,} 
\usepackage[colorlinks=true,linkcolor=blue,citecolor=blue]{hyperref}%
\usepackage{orcidlink}

\newcommand{\nustar}{{\it NuSTAR}}

\def\aap{A\&A}

\def\apjl{ApJL}
\def\apjs{ApJS}

\newcommand{\ha}{H$\alpha$}

\newcommand{\hb}{H$\beta$}

\newcommand{\oiii}{[O{\,\sc iii}]}

\usepackage{graphicx}
\usepackage{txfonts}
\begin{document} 
   \title{Searching for dying active galactic nuclei at scales from jet to narrow line region}


   \author{Bing Lyu \orcidlink{0000-0001-8879-368X}
          \inst{1} \fnmsep \thanks{lyubing@pku.edu.cn}
          \and
          Xue-Bing Wu \orcidlink{0000-0002-7350-6913}
          \inst{1,2} \fnmsep \thanks{wuxb@pku.edu.cn}
           \and        
          Qingwen Wu \orcidlink{0000-0003-4773-4987} \inst{3}
          \and
          Xu-Liang Fan \orcidlink{0000-0003-0988-9910} \inst{4}
          \and
          Linhui Wu \orcidlink{0000-0003-3454-6522} \inst{5}     
          \and
          Hao Liu \orcidlink{0000-0001-5525-0400} \inst{6}   
          \and
          Shi-Ju Kang \orcidlink{0000-0002-9071-5469} \inst{7}   
          \and
          Junjie Jin \orcidlink{0000-0002-8402-3722} \inst{8}  
          }
   \institute{Kavli Institute for Astronomy and Astrophysics, Peking University, Beijing 100871, People's Republic of China\\
              \email{lyubing@pku.edu.cn}          
           \and
        Department of Astronomy, School of Physics, Peking University, Beijing, 100871, People's Republic of China \\
             \email{wuxb@pku.edu.cn}
             \and 
             Department of Astronomy, School of Physics, Huazhong University of Science and Technology,
1037 Luoyu Road, Wuhan, 430074, People's Republic of China   
            \and
            School of Mathematics, Physics and Statistics, Shanghai University of Engineering Science, Shanghai 201620, People's Republic of China         
          \and
            Shanghai Astronomical Observatory, Chinese Academy of Sciences, 80 Nandan Road,
Shanghai, 200030, People's Republic of China            
              \and
              Yuxi Normal University, No. 134 Fenghuang Road, Yuxi, Yunnan, 653100, People's Republic of China
             \and
             School of Physics and Electrical Engineering,  Liupanshui Normal University,  Liupanshui, Guizhou, 553004, People's Republic of China
             \and
             Key Laboratory of Optical Astronomy, National Astronomical Observatories, Chinese Academy of Sciences, Beijing 100012, People's Republic of China}

   \date{Received  , 2026; accepted  , 2026}

  \abstract             
   {}
   { Multi-wavelength emission from different components reveal the history of AGN activity. Dying AGNs with a drastic decline in nuclear activity can shed light on the coevolution of supermassive black holes and their host galaxies.  }
   { We present a systematic search for dying AGNs by cross-matching the radio galaxies catalog from the Sloan Digital Sky Survey (SDSS) with [O{\,\sc iii}] emission line tracing the emission from the narrow-line region (NLR) and low-frequency radio survey data tracing the emission from the large-scale jet/lobes from the LOFAR Two-metre Sky Survey (LoTSS), the GMRT 150MHz all-sky radio survey (TGSS),  and the GaLactic and Extragalactic All-sky MWA survey (GLEAM). The dying AGN candidates have much lower [O{\,\sc iii}] luminosity compared to radio luminosity in the scaling relation. We systematically analyze their properties, including the BPT diagram, MIR color, radio and MIR luminosity, and the star formation history of host galaxies.  }
   { {We find 17 dying AGN candidates selected from a radio galaxy sample. These candidates have: galaxy-like MIR color (W1 $-$ W2 < 0.8) similar to the two well-known dying AGNs (Arp 187 and NGC 7252); systematically fainter MIR and low-frequency radio luminosities; much lower star-forming rate over the lookback time. The multiwavelength observational results imply that these dying AGN candidates are indeed in a dying accretion state following an evolutionary sequence.   } 
   }
   { These dying AGN candidates may represent an earlier phase of declining nuclear activity analogous to the known dying AGNs. The further study of the dying AGN is crucial to understanding how AGN activity ceases and evolves with star formation history in its host galaxy.  }


   \maketitle
   \nolinenumbers
%

\section{Introduction} \label{sec:intro}
Active galactic nuclei (AGNs) are fueled by intense accretion processes onto supermassive black holes (SMBH), producing a large amount of broad-band electromagnetic emission. The emission across different wavelengths originate from distinct components at various scales. Despite their diverse observational manifestations, AGNs can be understood within a unified framework characterized by a small number of physical parameters, such as the viewing angle, black hole mass, and whether a relativistic jet is present \citep{1993ARA&A..31..473A,Netzer2015}.

In the AGN unified model, hard X-ray emission arises from the inverse Compton scattering of disk photons in a hot, diffuse corona surrounding the inner accretion flow  \citep{1991ApJ...380L..51H,2015MNRAS.451.4375F}. The optical to ultraviolet continuum is primarily attributed to thermal emission from a geometrically thin, optically thick accretion disk \citep{1973A&A....24..337S}. Broad emission lines originate in the fast-moving gas clouds of the broad-line region \citep[BLR, sub-parsec scales; ][]{2021iSci...24j2557C}. At larger scales, a dusty torus absorbs a significant portion of the central radiation and re-emits it in the infrared band \citep{2014ApJ...788..159K,2022A&A...667A.140G}. Type 1 AGNs are face-on and the BLR is visible to us. The BLR is obscured by the surrounding torus in type 2 AGNs with only narrow emission lines. Narrow emission lines come from the more distant, slowly moving clouds of the narrow-line region \citep[NLR, hundreds to thousands of parsecs;][]{2017ApJ...837...91B}. Relativistic jets, when present, dominate the emission at radio wavelengths and can reach from several tens of kpc to several Mpc \citep{1995PASP..107..803U,2023JApA...44...13D}.





In recent years, the inclination-dependent AGN unified model has been challenged by the discovery of changing-look AGNs (CLAGNs), which experience the disappearance of broad emission lines,  usually accompanied by the decline of multi-wavelength continuum emission or vice versa \citep[see a recent review in][]{2023NatAs...7.1282R}.

The panchromatic observational signature provides the foundation for identifying AGNs \citep[e.g.,][]{2022ApJ...941..191L} and serves as a powerful tool for probing extreme physical processes and the co-evolution of galaxies and their central SMBHs \citep[e.g.,][]{2013ARA&A..51..511K}. The multi-wavelength observation can trace the different components of AGN's past activity at different scales. As the accretion rate decreases over cosmic time, AGN may enter a state of decline, transitioning into ``fading'' or ``dying'' phases. Fading AGNs refer to AGNs with weaker current luminosity compared to that of past AGN activity \citep[e.g.,][]{2019ApJ...870...65I}.  Fading AGNs are experiencing the transition into a ``quiescent''  state, which is much shorter than the AGN lifetime \citep[e.g.,][]{2020ApJ...905...29E,2022ApJ...936..162S,2023ApJ...950..153F,2025PASJ...77.1350M}.

The Galaxy Zoo project discovered several fading AGNs based on the different energy budget from the accretion disk and NLR \citep{2008MNRAS.389.1179L}. A well-known fading AGN is IC 2497, which shows a much weaker NLR bolometric luminosity than expected from  an AGN nuclear luminosity \citep{2012AJ....144...66K}. {\citet{2020ApJ...905L...2C} reported a faint AGN, AKARI J0916248+073034, with a weaker mid-infrared (MIR) radiation compared to the luminous \oiii\, emission. The hard X-ray luminosity based on \nustar\,observation is only 3.6\% of that expected from \oiii\, emission, which suggests that this source is in a fading status. }   \citet{2020ApJ...905...29E} performed a systematic search for faded AGNs using the AGN scaling relations and optical, X-ray, and MIR luminosities. Based on the spatially resolved integral field unit (IFU) spectroscopic data, \citet{2024MNRAS.529.4500M} identified a fading AGN, SDSS J220141.64+115124.3, in the Mapping Nearby Galaxies at Apache Point Observatory (MaNGA) survey. {In a recent work, \citet{2026arXiv261107028C} performed a systematic search for fading AGNs in MaNGA survey and found 33 fading AGNs with weaker nuclear AGN activity compared to that at larger radii. }

Dying AGNs represent the later stages of the fading AGNs \citep[e.g.,][]{2019ApJ...870...65I,2020RAA....20..122W,2022ApJ...938...75P}. The AGN signature is ``dead'' currently in small scale, but the past AGN activity is still alive for dying AGNs \citep[see Table 3 in][ for more detailed description and comparison]{2019ApJ...870...65I}, which offer insights into the halt of accretion processes of the central engine and subsequent transition into the ``dead'' state. A typical dying AGN, Arp 187 has been studied in detail, which experiences an extreme decline by more than three orders of magnitude for hard X-ray luminosity \citep{2019ApJ...883L..13I,2019ApJ...870...65I}. \citet{2013ApJ...773..148S} reported that the prototypical merger remnant NGC 7252 might experience a decline by a factor of 3 orders of magnitude in the active nucleus in the past years, as another dying AGN \citep{2019ApJ...870...65I}. 

Radio galaxies (RG) are important to understand the connection between jet and accretion physics in radio-loud AGNs. Based on the radio morphology and jet power, radio galaxies are divided into FR I sources with bright jets in the nucleus and FR II sources with two bright hot spots at the outer lobes \citep{1974MNRAS.167P..31F}. FR II sources can be further divided into high excitation galaxies (HEG) and low excitation galaxies \citep[LEG;][]{1994ASPC...54..201L}.  The nuclear activity can also have a huge impact on the star formation history and surrounding material. \citet{2011A&A...527L...2C} discovered a new spectroscopic class of relic radio galaxies with \oiii/\hb $\, \lesssim 0.5$ from the 3CR radio galaxies sample, which indicates an extremely low level of gas excitation. These relic AGNs should experience the decline of nuclear activity. {When the central engine switches off, \oiii\, emission fades rapidly, with a recombination timescale of $\sim 10^{3}$~years for typical NLR densities \citep{2017ApJ...848...42K}. In contrast, the relativistic electrons in the radio lobes cool predominantly through synchrotron radiation, inverse-Compton scattering off the cosmic microwave background, and adiabatic expansion. Their radiative lifetime is typically $\sim 10^{7}$--$10^{8}$~yr for canonical lobe magnetic fields of a few $\mu$G and observing frequencies around 150\, MHz \citep[e.g., the synchrotron cooling formula in][]{condon92}, consistent with recent spectral-ageing measurements that yield ages of $\sim 3$--$43$~Myr for radio sources \citep[e.g.,][]{2026MNRAS.550g1328D}. This difference in radiation mechanisms and cooling timescales provides a powerful diagnostic for identifying dying AGNs. }

The further study of fading/dying AGNs would refine our understanding of the lifetimes of AGNs and their impact on galaxy formation and evolution.  In this work, we compile a sample of dying AGN candidates by combining low-frequency radio survey data and optical \oiii\, data from the Sloan Digital Sky Survey (SDSS) based on a sample of radio galaxies. We compare the low-frequency radio and MIR properties of the dying AGNs to those of other radio galaxies. In addition, we study the star formation history of dying AGNs based on their SDSS spectra with \texttt{Prospector} and compare to that of normal radio galaxies and turn-off CLAGNs. We aim to understand how the cessation of central engine activity is associated with the star formation history. Throughout this work, we adopt a flat $\Lambda-$CDM cosmological model with $H_0$=70 km s$^{-1}$ Mpc $^{-1}$, $\Omega_{m}$=0.27, and $\Omega_{\Lambda}=0.73$.


\begin{figure*}[ht!]
\centering
\begin{tikzpicture}
    \matrix[matrix of nodes]{
     \includegraphics[width=0.3\textwidth]{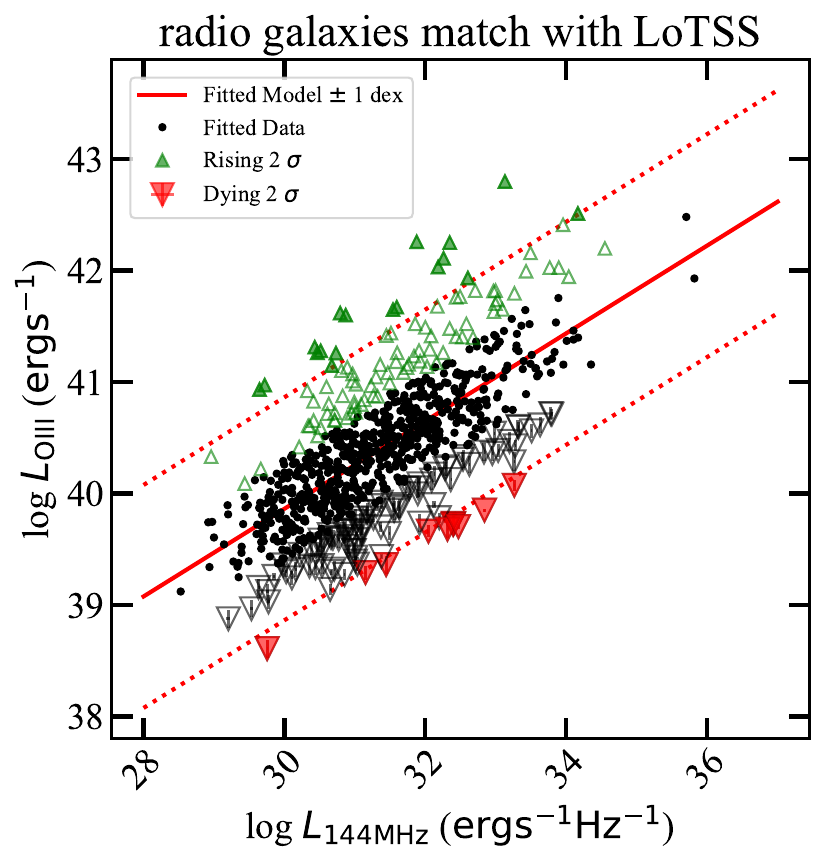} & 
     \includegraphics[width=0.3\textwidth]{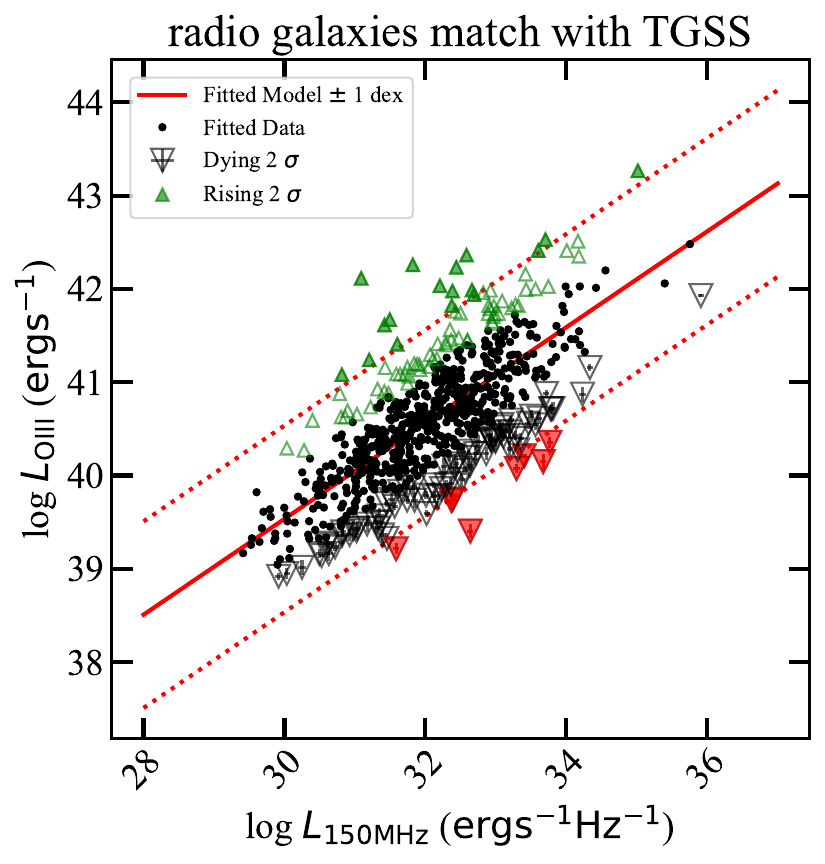}  & 
     \includegraphics[width=0.3\textwidth]{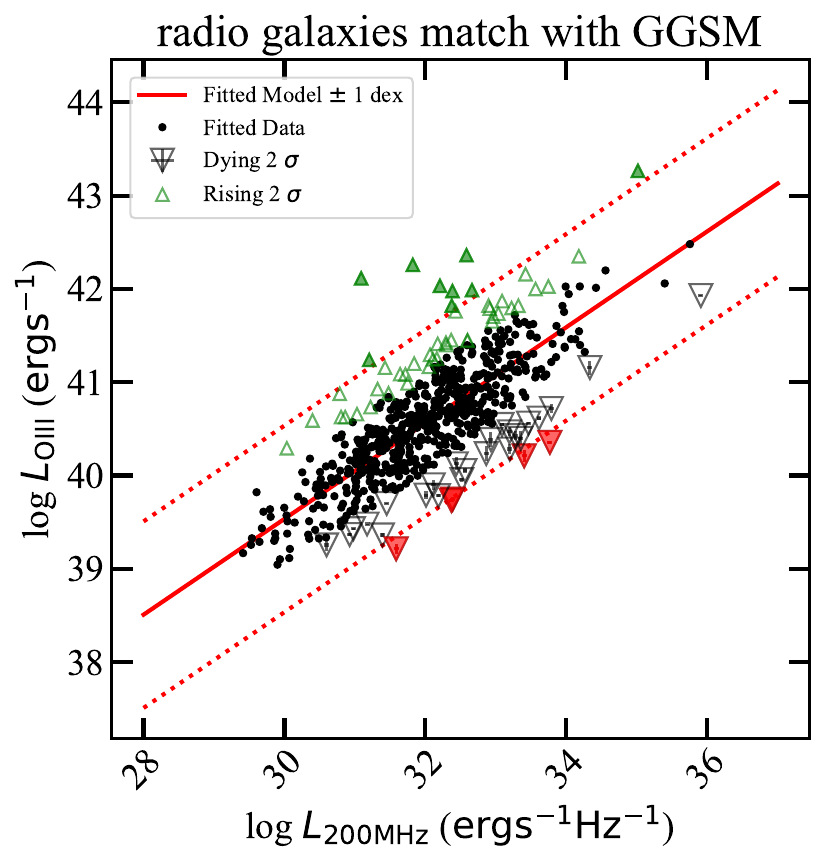}  \\       
    };
\end{tikzpicture}
\caption{The \oiii\, luminosity $L$(\oiii) vs. the low-frequency radio luminosity for radio galaxies reported by \citet[][]{2012MNRAS.421.1569B}. The rising and dying sources are 1 dex above/below the best fitting lines out of 2$\sigma$ region.  }
\label{pic:OIII_Lradio}
\end{figure*} 

\section{Dying AGN candidate sample} \label{sec:sam}

We search for dying AGN candidates based on the \oiii\, luminosity (log $L_{\rm OIII}$\,) and the low-frequency radio luminosity (log$L_{\rm R}$) linear relation, where the $L_{\rm OIII}$\, traces the emission from NLR at kpc scale and $L_{\rm R}$ traces the radiation from the {jet/lobes at a larger distance.} 

\subsection{SDSS radio galaxies sample}
Initially, we construct our dying AGN candidate sample from 18286 SDSS radio galaxies{\footnote{\url{https://wwwmpa.mpa-garching.mpg.de/SDSS/DR7/raw_data.html}}} \citep[][]{2012MNRAS.421.1569B}. This sample is constructed by combining the SDSS DR7 sources \citep{2009ApJS..182..543A} with the NRAO VLA Sky Survey \citep[NVSS; ][]{1998AJ....115.1693C} and the Faint Images of the Radio Sky at Twenty centimetres survey \citep[FIRST; ][]{1995ApJ...450..559B}. {These sources are cross-matched following the method in \citet{2005MNRAS.362....9B} with lower limit flux of 5\,mJy. 15300 out of 18286 sources are classified as radio-loud AGN, which is taken as the parent sample \citep[see Appendix A in][ for more detailed criteria of classification between AGN and star-forming galaxy ]{2012MNRAS.421.1569B}. There are 12302 out of 18286 sources with redshift less than 0.3, of which 9323 are radio-loud AGN. }

\subsection{Low-frequency radio surveys}
{The low-frequency radio flux traces the synchrotron emission from the jet and lobes on physical scales of up to \(\sim\)10 kpc, which encompass the typical radio morphology of the parent sample of \citet[][]{2012MNRAS.421.1569B}.} In order to cross-match the dying AGN candidates, we utilize three different low-frequency radio survey data from the LOFAR Two-metre Sky Survey \citep[LoTSS;][]{2022A&A...659A...1S}, the GMRT 150MHz all-sky radio survey \citep[TGSS;][]{2017A&A...598A..78I}, and the GaLactic and Extragalactic All-sky MWA survey \citep[GLEAM;][]{2015PASA...32...25W,2017MNRAS.464.1146H}, which are performed by the LOw-Frequency ARray \citep[LOFAR;][]{2013A&A...556A...2V}, the Giant Metrewave Radio Telescope \citep[GMRT;][]{1991CSci...60...95S}, and the Murchison Widefield Array \citep[MWA;][]{2007AAS...211.1101L}, respectively. {The three radio surveys provide the widest sky coverage among existing low-frequency radio surveys and operate at very similar frequencies.} LoTSS has a median rms sensitivity of 71 $\mu$Jy/beam at a resolution of 6 arcsec for the full bandwidth Stokes I continuum maps with a central frequency of 144 MHz  \citep{2019A&A...622A...1S}. {We adopt the table from the second data release of LoTSS \footnote{\url{http://cdsarc.u-strasbg.fr/viz-bin/cat/J/A+A/659/A1}} \citep{2022A&A...659A...1S}. }TGSS has a median rms background noise of 3.5\,mJy per beam and a typical resolution of 25 arcsec with a central frequency of 150 MHz \citep{2017A&A...598A..78I}. {We adopt the data from the first alternative data release TGSS ADR1\footnote{\url{http://vizier.nao.ac.jp/viz-bin/cat/J/A+A/598/A78}} \citep{2017A&A...598A..78I} to crossmatch with the sample. }GLEAM has a median rms noise of 10-50\,mJy per beam with a resolution of $\sim$2 arcmin centred at 200\,MHz \citep[][]{2017MNRAS.464.1146H}. {We adopt the data from the GLEAM EGC catalog version 2\footnote{\url{http://vizier.nao.ac.jp/viz-bin/cat/VIII/100}} \citep{2017MNRAS.464.1146H}. 
Each survey offers complementary strengths in searching for and study of dying AGNs. LoTSS provides the deepest images and best resolution, essential for detecting faint extended emission from dying AGNs. TGSS offers uniform all‑sky coverage with moderate depth. GLEAM implements broad‑band spectral information (20 MHz channels across 72–231 MHz) that helps constrain the spectral shape of dying AGN candidates. }

We present the process of cross-matching and sample selection of dying AGN candidates in \autoref{tab:sample_reduction}, and simply describe it below. The critical angular separations for cross-matching LoTSS, TGSS, and GLEAM with SDSS are 3 arcsec, 3 arcsec, and 10 arcsec, respectively \citep[e.g.,][]{2018ApJ...869..133F,2024ApJ...966...53F}. We require that the signal-noise-ratio (SNR) of the \oiii\, line is larger than 5. We present the log $L_{\rm OIII}$\,-log$L_{\rm R}$ relation for the samples in \autoref{pic:OIII_Lradio}. The best-fitting line is obtained by excluding the 2 $\sigma$ outliers. The best-fitting lines are log $L_{\rm OIII}$\,=0.39 $\times$ log$L_{\rm R}$ +28.06, log $L_{\rm OIII}$\,=0.51 $\times$ log$L_{\rm R}$ +24.13, and log $L_{\rm OIII}$\,=0.58 $\times$ log$L_{\rm R}$ +21.63, for LoTSS, TGSS, and GLEAM sample, respectively. The outliers 1 dex below the best-fitting line are further selected as the dying AGN candidates, which ensure that the \oiii\, luminosity is significantly lower than that predicted by radio luminosity from normal radio galaxies. We remove duplicate sources with the priority of LoTSS $>$ TGSS $>$ GLEAM based on their sensitivity and resolution. {Since the three radio surveys have slightly different observing frequencies, we adopt K correction to convert the luminosity to a unified frequency (i.e., 144\,MHz and 178\,MHz) with a spectral index $\alpha$ of 0.7 \citep[$f_{v}\propto$ $v^{-\alpha}$; e.g.,][]{2024ApJ...966...53F}.  We obtained 17 dying AGN candidates and 43 rising AGN candidates that are classified as radio-loud AGN in \citet{2012MNRAS.421.1569B}, which separates radio sources into star-forming galaxies and radio-loud AGN based on the relationship between 4000\AA\, break, emission line diagnostics (BPT), and the relation between the \ha\, emission line luminosity and the radio luminosity. In the final 17 dying AGN candidate sample, 6 sources have multiple NVSS components and 8 sources have single NVSS component but multiple components resolved by FIRST, which implies that they might be extended sources. Three sources have a single component in both NVSS and FIRST.   We present the properties of dying AGN candidates in \autoref{tab:dying} in the appendix.


{\cite{2020RAA....20..122W} compiled a sample of FR I and FR II sources from \cite{2019ApJ...879..107F} and found that Hercules A might have been in dying accretion state with much lower radio core  emission according to the $L_{\rm OIII}$\,-$L_{\rm R}$ relation. The best-fitting line for this sample is log $L_{\rm OIII}$\,=0.73 $\times$ log$L_{\rm 178 {\rm MHz}}$ +16.60, which might imply an effective approach to search for dying AGN candidates. 
\citet{2010A&A...509A...6B} also reported a linear relation between line luminosity and radio power for the 3CR sample. They got the best-fitting line of $L_{\rm OIII}$\,=1.15 $\times$ log$L_{\rm 178 {\rm MHz}}$ +2.96, and $L_{\rm OIII}$\,=0.99 $\times$ log$L_{\rm 178 {\rm MHz}}$ +7.65, for HEG and LEG in the 3CR sample \citep{2010A&A...509A...6B}. The relic galaxies are reported with much lower $L_{\rm OIII}$ predicted by the correlation and extremely low excitation galaxies (ELEG) with \oiii/\hb $\,\lesssim 0.5$ \citep{2011A&A...527L...2C}.     \citep{1983MNRAS.204..151L,2004MNRAS.349..503G} investigated the bright 
3CRR catalogue \footnote{\url{https://3crr.extragalactic.info/cgi/database}}. We fit the linear correlation for the 3CRR sample and get  
$L_{\rm OIII}$\,=0.70 $\times$ log$L_{\rm 178 {\rm MHz}}$ +18.83, and $L_{\rm OIII}$\,=0.65 $\times$ log$L_{\rm 178 {\rm MHz}}$ +20.05 for HEG and LEG samples. Our sample shows the same trend with these radio sources for the increasing line luminosity with radio power relation, and is more similar to low-luminosity and low-excitation sources. We plot the  $L_{\rm OIII}$\,-$L_{\rm R}$ diagram for these radio galaxies altogether for comparison in \autoref{pic:OIII_Lradio_all}. }

\begin{figure}[ht!]
\centering
\includegraphics[width=0.4\textwidth]{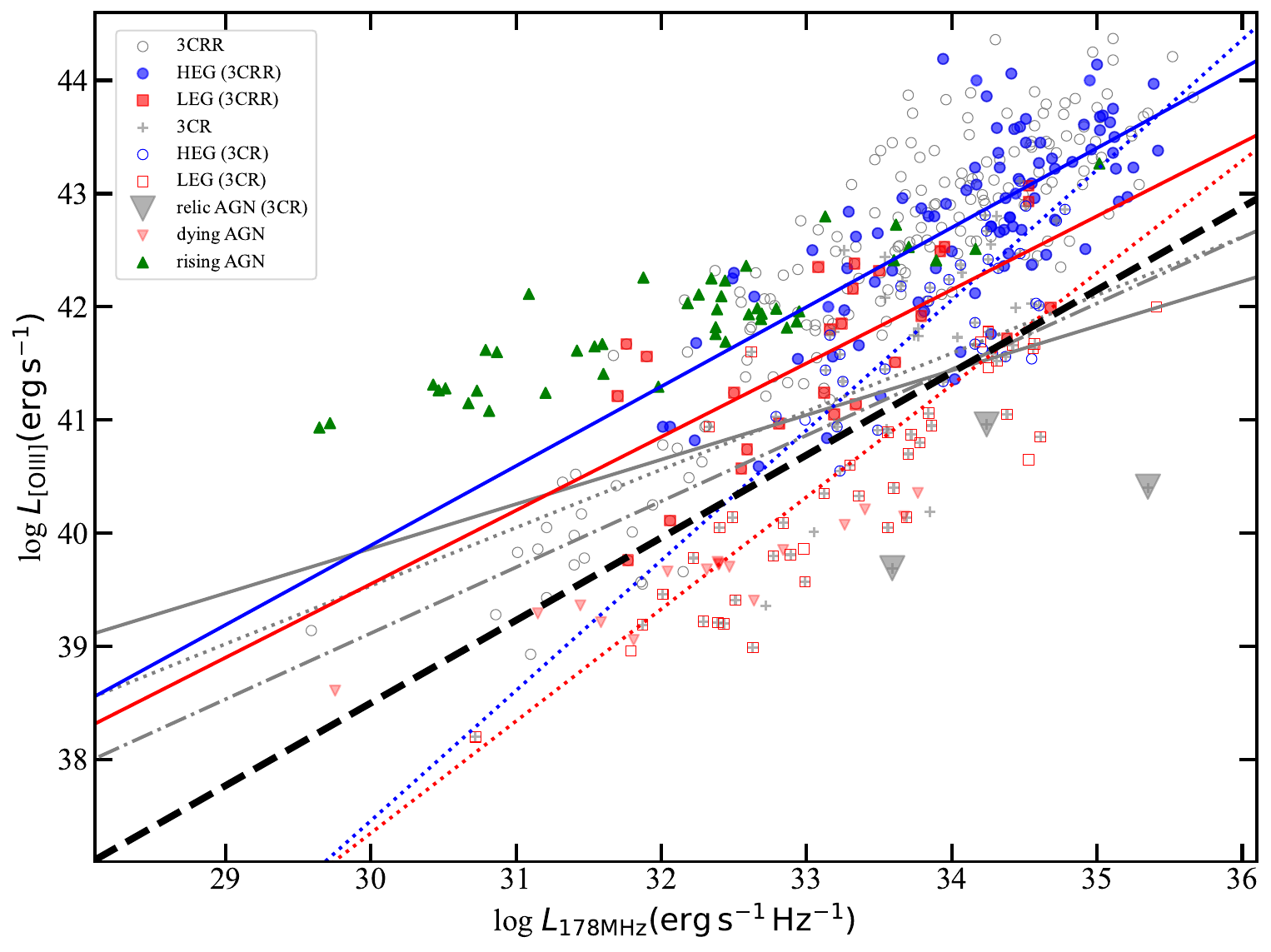}
\caption{The \oiii\, luminosity $L$(\oiii) vs. the low-frequency radio luminosity for the radio galaxies and other sources for comparison. The dashed line represent the best-fitting relation for FRI and FRIIs from \citet{2020RAA....20..122W}. The blue (red) straight lines are best-fitting relations for HEG (LEG) from the 3CRR sample \citep{1983MNRAS.204..151L,2004MNRAS.349..503G}. The dotted lines are adopted from the linear correlations for 3CR samples in \citet{2010A&A...509A...6B}. The gray straight, dotted, and dash-dotted lines are best-fitting lines for samples from LoTSS, TGSS, and GLEAM in \autoref{pic:OIII_Lradio}.}
\label{pic:OIII_Lradio_all}
\end{figure}

\begin{table*}[h!]
\centering
\caption{Number of dying AGN candidate selected in three radio surveys.}
\label{tab:sample_reduction}
\setlength{\tabcolsep}{5pt} 
\begin{tabular}{clccc}
\hline\hline
\noalign{\smallskip}
Description & Criterion & LoTSS & TGSS & GLEAM \\
\noalign{\smallskip}
\hline
\noalign{\smallskip}
Parent sample & Radio-loud AGNs from \citet{2012MNRAS.421.1569B} & \multicolumn{3}{c}{15300} \\ \hline \\
Crossmatch radii & 3, 3, and 10 arcsec for LoTSS, TGSS, and GLEAM & 4318 & 3496 & 1441 \\
\oiii\,cut &  SNR$_{\rm \oiii}>5$ &  827 & 725 & 351 \\ \hline \\
Linear fit for $L_{[{\rm O\,III}]}$–$L_{\rm radio}$ relation & 2$\sigma$ outliers below the relation &  96 & 85 & 29 \\
Additional condition & 1dex below the best-fitting line & 10 & 8 & 4\\ 
Unique sources after removing duplicate & priority: LoTSS > TGSS > GLEAM & 10 & 6  & 1 \\ \hline \\
\end{tabular}
\begin{minipage}{0.95\textwidth} 
\footnotesize
\end{minipage}
\end{table*}

The Baldwin, Phillips, and Terlevich (BPT) diagnostic \citep[e.g.,][]{1981PASP...93....5B,2001ApJ...556..121K,2003MNRAS.346.1055K,2007MNRAS.382.1415S} is a fundamental tool to classify the ionizing sources in galaxies based on the optical emission line ratios. We present the BPT diagram for those radio galaxies in \autoref{pic:BPT}. {The emission line measurements are adopted from the MPA-JHU DR7 release of spectrum measurements\footnote{\url{https://wwwmpa.mpa-garching.mpg.de/SDSS/DR7/raw_data.html}} \citep[also adopted in][]{2012MNRAS.421.1569B}. }

\begin{figure*}[ht!]
\centering
\includegraphics[width=0.9\textwidth]{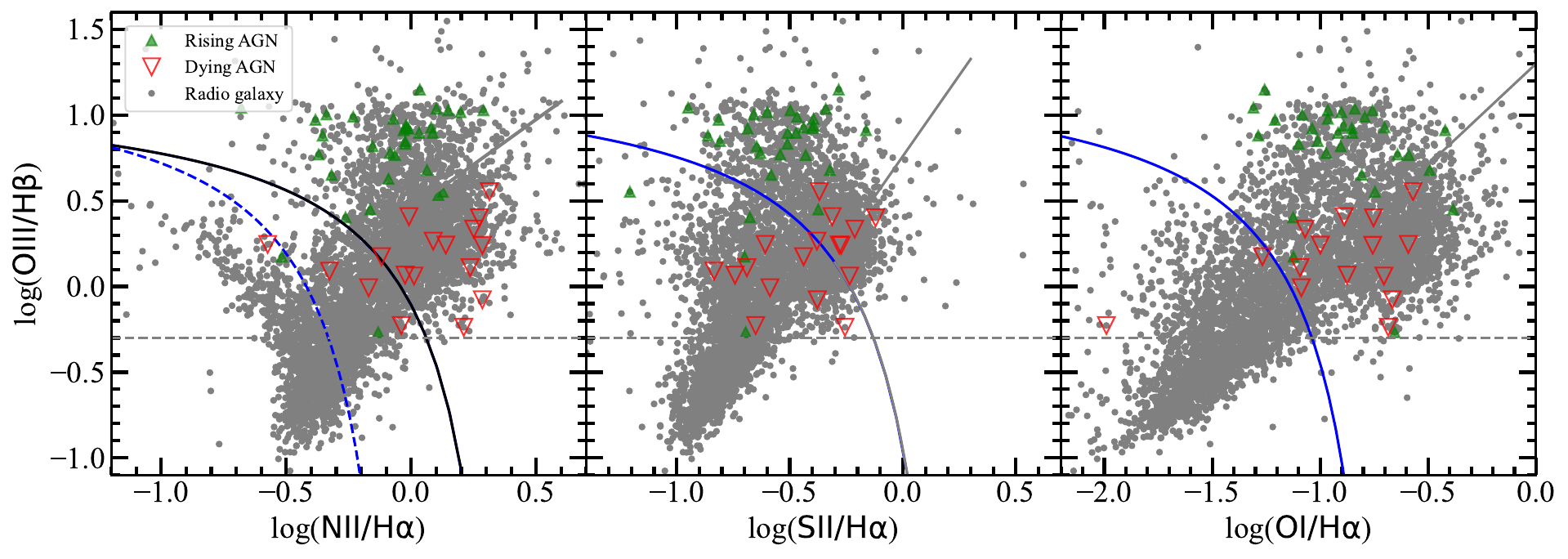	}
\caption{BPT diagram for radio galaxies reported by \citet[][]{2012MNRAS.421.1569B}.   }
\label{pic:BPT}
\end{figure*}

The WISE MIR color-color diagram is an effective indicator for AGN activity and star forming since different types of sources occupy distinct regions \citep[e.g.,][]{2010AJ....140.1868W,2012ApJ...753...30S,2012MNRAS.426.3271M}. {We cross-matched SDSS optical positions of the dying AGN candidates to the AllWISE multi-epoch photometry table using a search radius of 3 arcsec. For sources with multiple WISE counterparts within the radius, the closest match was adopted. We required that the number of point-spread-function (PSF) components used in
profile fitting is less than 3 and frames are unaffected (\texttt{cc\textunderscore flags}=`0000') and are not actively deblended \citep[na$=$0; ][]{2019MNRAS.483.2362R,2022ApJ...927..227L}.  We find that all sources have reliable photometric detection in the W1 and W2 bands with SNR $>$20, while 5 and 13 detections have low SNR ($<$3) in the W3 and W4 bands. For those low SNR detections, we find that W3 $<$12.8 mag and W4 $<$10 mag.} The MIR color-color diagram is presented in \autoref{pic:wisecolor}. All of the dying AGN candidates show galaxy-like colors (W1 $-$ W2 < 0.8) and they exhibit broader distributions in W2 $-$ W3 and W3 $-$ W4 compared to the known dying AGNs \citep[e.g., Arp 187 and NGC 7252;][]{2019ApJ...870...65I}.

\begin{figure*}[ht!]
\centering
\includegraphics[width=0.7\textwidth]{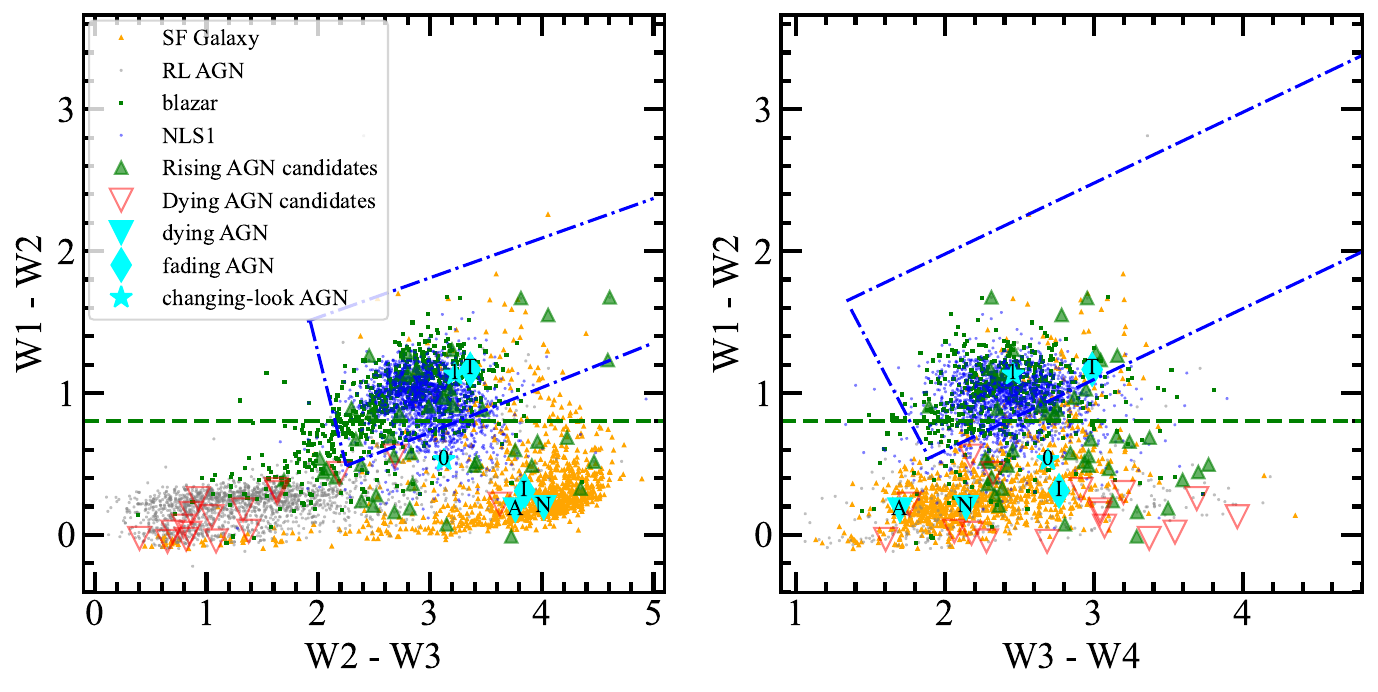	}
\caption{WISE color-color diagram for different types of sources. Data for star-forming (SF) galaxy, radio loud (RL) AGN, blazar, and NLS1 are adopted from \citet{2024ApJ...966...53F}. The green dashed line represents W1 $-$ W2 = 0.8, above which sources show AGN-like MIR color \citep[e.g.,][]{2012ApJ...753...30S,2013AJ....145...55Y,2020ApJ...889...46S}. The blue hatched wedge represents the selection criterion in \citet{2012MNRAS.426.3271M}. The typical known dying AGNs (for clarity: `A' for Arp 187 and `N' for NGC 7252), fading AGNs (`I' for IC 2497 and `T' for Teacup galaxy), and changing-look AGNs (`0' for SDSS J015957.64+003310.5 and `1' for SDSS J101152.98+544206.4) are also presented, which are adopted from Table 3 in \citet{2019ApJ...870...65I}.
}
\label{pic:wisecolor}
\end{figure*}

The MIR band, \oiii\, and the low-frequency radio luminosity trace the emission from hot dust, NLR, and large-scale jets/lobes from AGNs' past activities, respectively. We present the MIR band and the low-frequency radio luminosity relations for radio galaxies in \autoref{pic:radiowiselum}. Each panel displays the luminosity in one of the four WISE bands (W1, W2, W3, W4) against the low-frequency radio luminosity. The sample also includes blazars, NLS1s, and star-forming galaxies for comparison \citep{2024ApJ...966...53F}.  Furthermore, the dying AGN candidates as a whole occupy a distinct region in the parameter space, showing lower MIR luminosity relative to radio luminosity compared to other populations.  Dying AGN candidates show systematically lower Eddington-scaled bolometric luminosity log$(L_{\rm bol}/L_{\rm Edd})< {-3} $ indicated by L \oiii\, as shown in \autoref{pic:LbolMbhLedd}.

\begin{figure*}
\centering
\begin{tikzpicture}
    \matrix[matrix of nodes]{
     \includegraphics[width=0.33\textwidth]{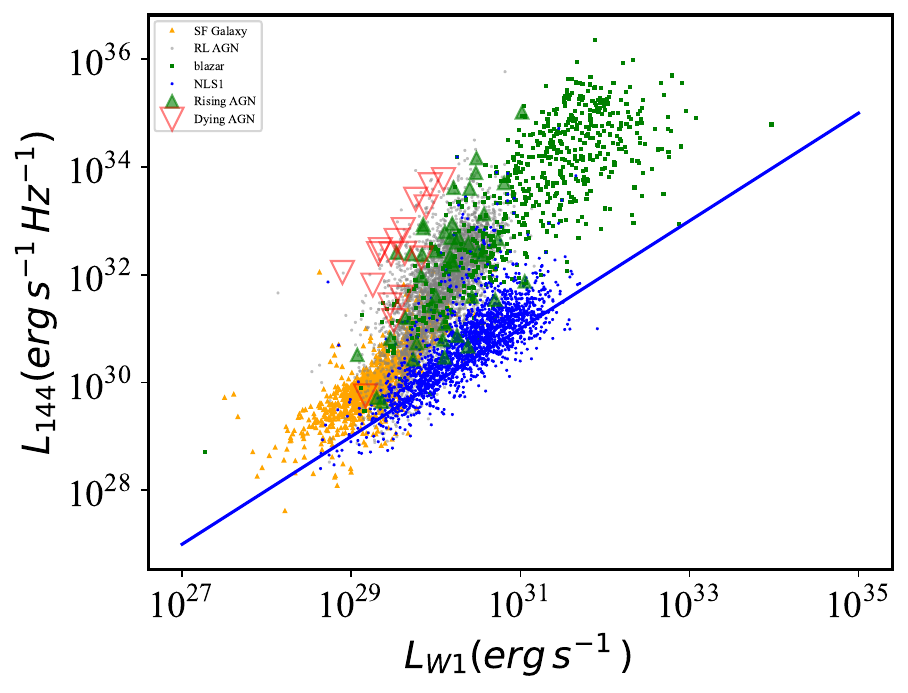} & 
     \includegraphics[width=0.33\textwidth]{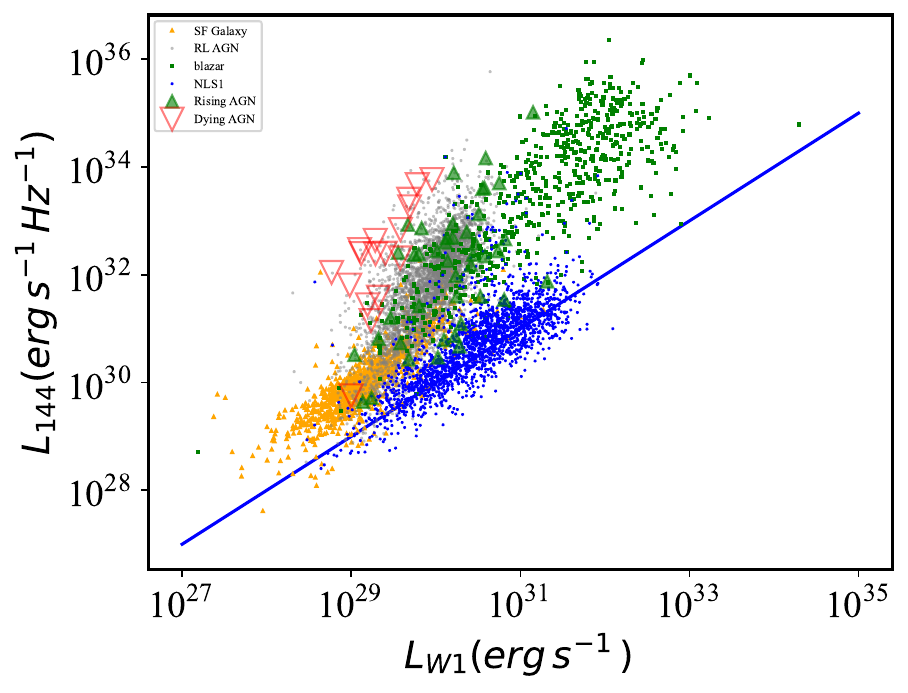}  \\
     \includegraphics[width=0.33\textwidth]{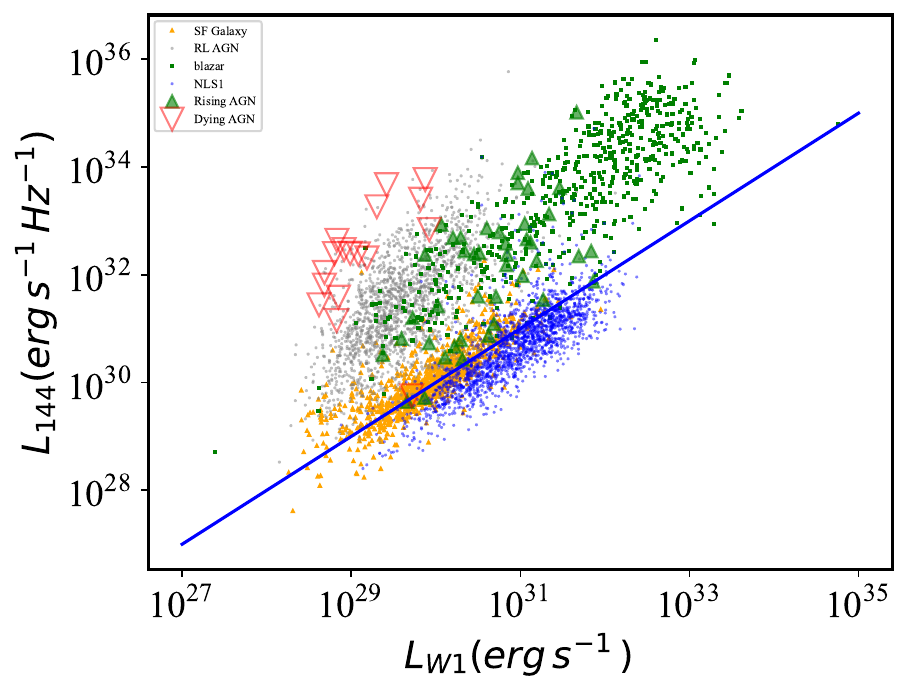}  &
     \includegraphics[width=0.33\textwidth]{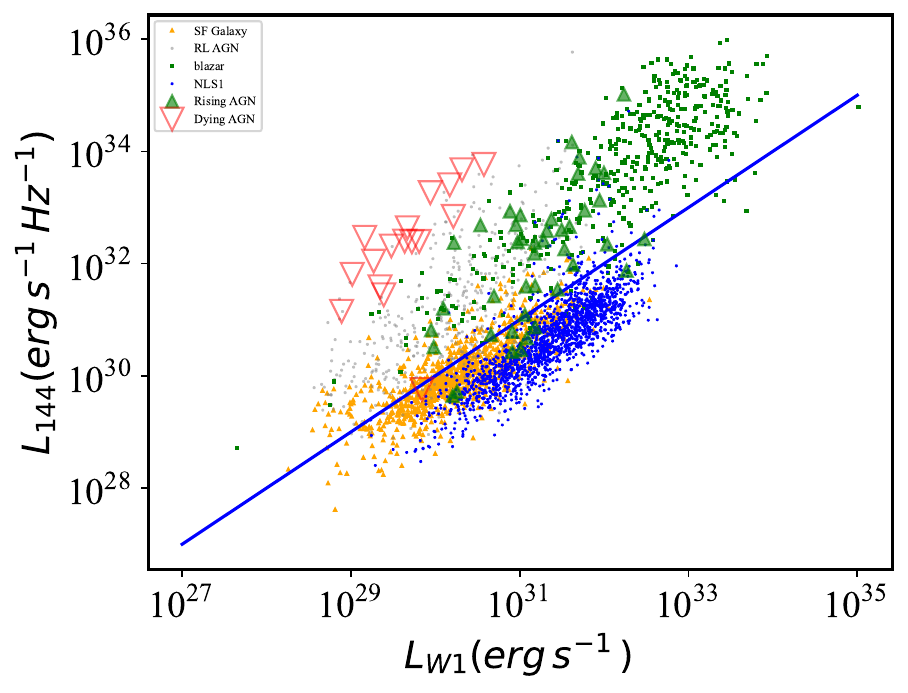}  \\           
    };
\end{tikzpicture}
\caption{The radio and MIR band luminosity relations for radio galaxies. The blue solid lines represent the one to one relation.}
\label{pic:radiowiselum}
\end{figure*}

\begin{figure}
\centering
\includegraphics[width=0.49\textwidth]{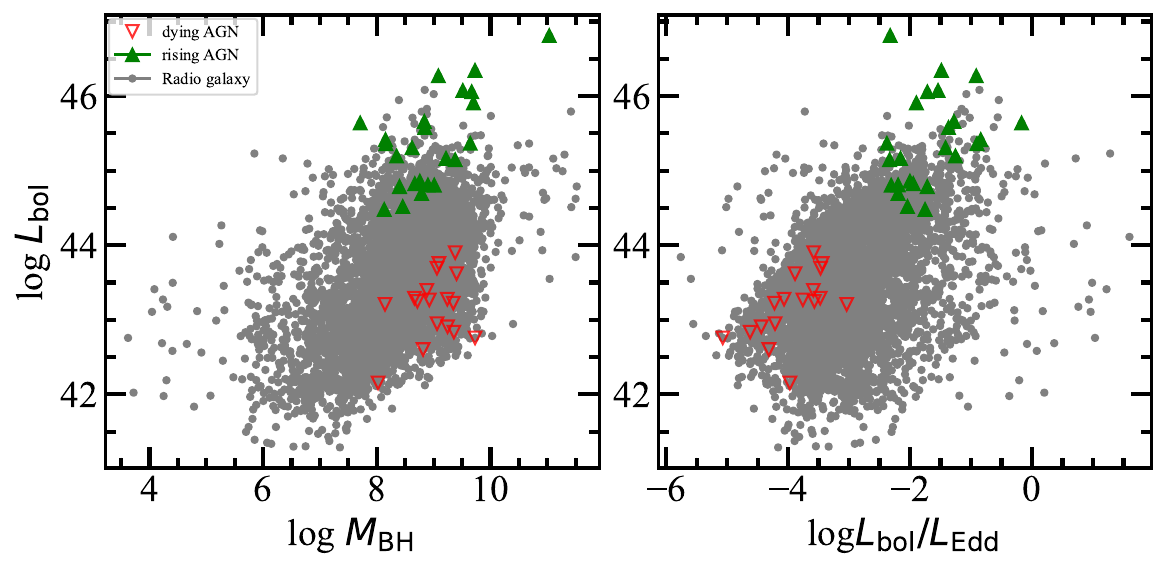}
\caption{Left panel: the correlation between the bolometric luminosity \citep[$L_{\rm bol}= 3500\times L$ \oiii\,; e.g.,][]{2004ApJ...613..109H,2022ApJ...938...75P} and $M_{\rm BH}$. The BH mass is estimated based on the $M_{\rm BH}- \sigma_{*}$ relation from \citet{2020ARA&A..58..257G}. Right panel: the correlation between $L_{\rm bol}$ and the Eddington ratio $(L_{\rm bol}/L_{\rm Edd})$.}
\label{pic:LbolMbhLedd}
\end{figure}

During the AGN dying phase, the star-forming activity might be regulated by the AGN feedback. We explore the star formation history of the dying AGN candidates by fitting the spectra of galaxies with \texttt{Prospector v1.4.0} Stellar Population Software \citep{2017ApJ...837..170L,2021ApJS..254...22J}. The detailed fitting procedure and parameter setup roughly follow \citet{2025ApJ...989..101V}. {We simply describe the configuration for the fitting here. The initial guess for stellar mass is adopted based on SDSS g and r band magnitudes and the mass-to-light ratios from \citet{2003ApJS..149..289B}. We only use the narrow-line spectrum. The emission lines that are likely contributed by AGN are masked to avoid the possible blue contamination from AGN. We apply a 50, 30, and 20 \AA\, mask to \ha, \hb, and other lines \citep[e.g., H$\gamma$; H$\delta$; \oiii\,$\lambda$ 5007\AA \,; see all lines that are masked in ][]{2025ApJ...989..101V}, respectively. We also ensure that any pixels have SNR $>$ 5 and uncertainty $>$0.   The redshift is fixed to the SDSS value. }

We estimate the star-forming rate (SFR) in the \texttt{continuity\_psb\_sfh} template. We estimate the surviving stellar mass using the output \texttt{mfrac} and \texttt{logmass} parameters, which quantify the fraction of surviving stellar mass and the stellar mass over the lifetime of the galaxy. The recent SFR is estimated as the median SFR of the last 10 Myr \citep[see ][]{2012ARA&A..50..531K,2025ApJ...989..101V}, and the specific star formation rate (sSFR) is SFR normalized by surviving stellar mass. We set an upper limit of SFR $< 10^{-3} M_{\odot}$ yr$^{-1}$ when the SFR can not be well constrained by the spectral fitting result \citep{2022ApJ...935..146S,2025ApJ...989..101V}.  We only fit the SDSS spectra. To keep consistency, the mass and SFR are simply increased by 0.37 dex and 0.66 dex to account for the calibration with photometry, as discussed in \citet{2025ApJ...989..101V}. This effect does not impact the relative position in the Mass–sSFR diagram, which is presented in \autoref{pic:sfr}. For comparison, we also fit the SDSS spectra of a sample of turn-off CLAGNs (7 are from \citet{2025ApJ...989..101V} and 58 are from \citet{2026ApJ...997..100W}) and 34 normal radio galaxies. Normal radio galaxies in the LoTSS sample are selected as a control sample by matching them in redshift and black hole mass with our dying AGN candidate sample. 

We present the combined star formation histories of those samples in \autoref{pic:sfh}. We estimate the BH mass based on the $M_{\rm BH}- \sigma_{*}$ relation from \citet{2020ARA&A..58..257G}. The BH mass and surviving stellar mass relation of our dying AGN candidates is consistent with the $M_{\rm BH}- M_{*}$ scaling relation from \citet{2020ARA&A..58..257G}. This also validates our measurement of stellar mass based on the spectral fitting with \texttt{Prospector}.


\begin{figure}
\centering
\includegraphics[width=0.44\textwidth]{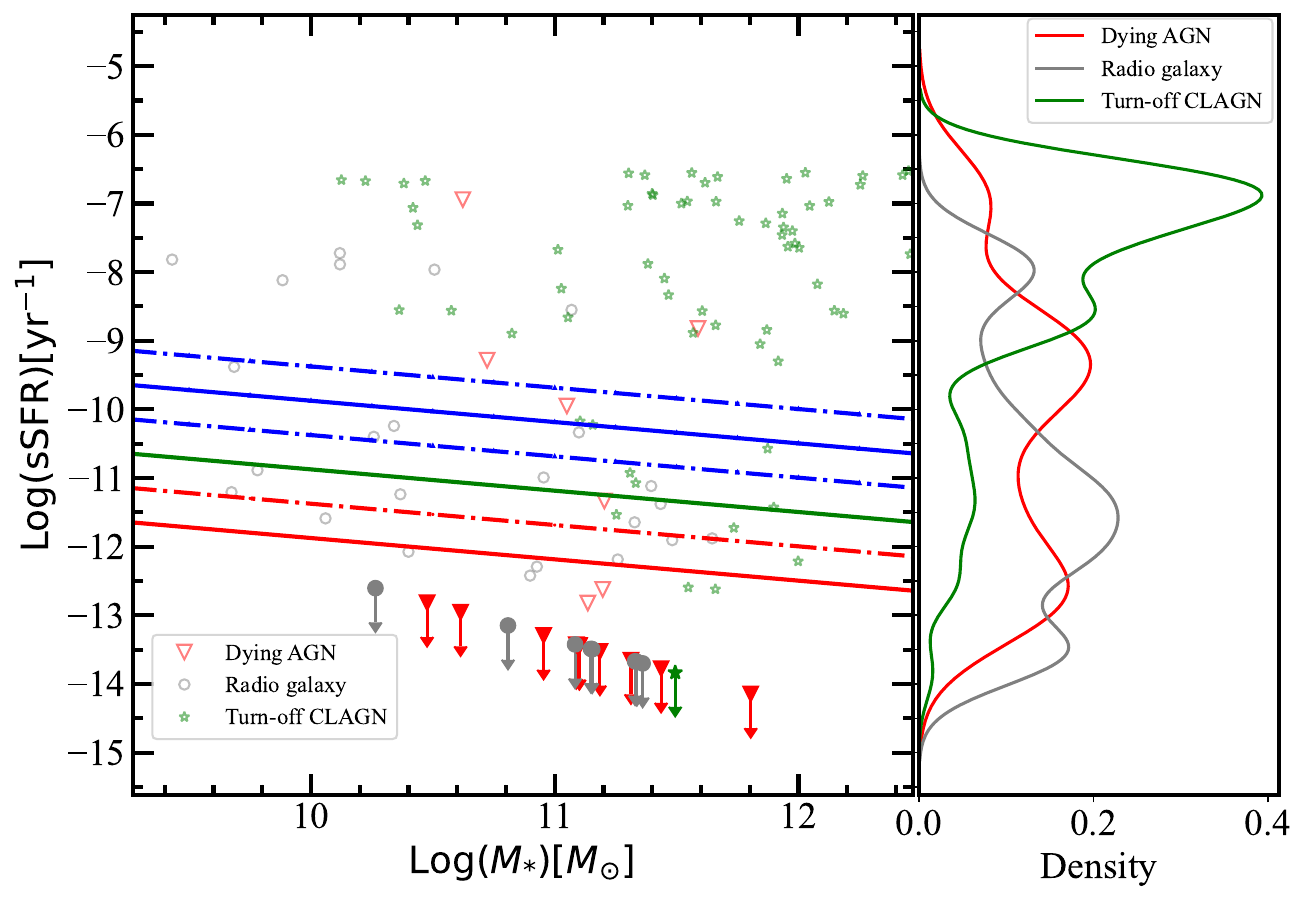}
\caption{The mass-sSFR relation for dying AGN candidates. The blue line represents the redshift-dependent mass-sSFR relation from \citet{2012ApJ...754L..29W} at $z$=0.0803 (the median redshift of our dying AGN sample). The results with recent SFR $< 10^{-3} M_{\odot}$ yr$^{-1}$ are marked as upper limit in the density plot. We present the results of the turn-off CLAGN and the radio galaxy as a control sample.}
\label{pic:sfr} 
\end{figure}

\begin{figure}
\centering
\includegraphics[width=0.42\textwidth]{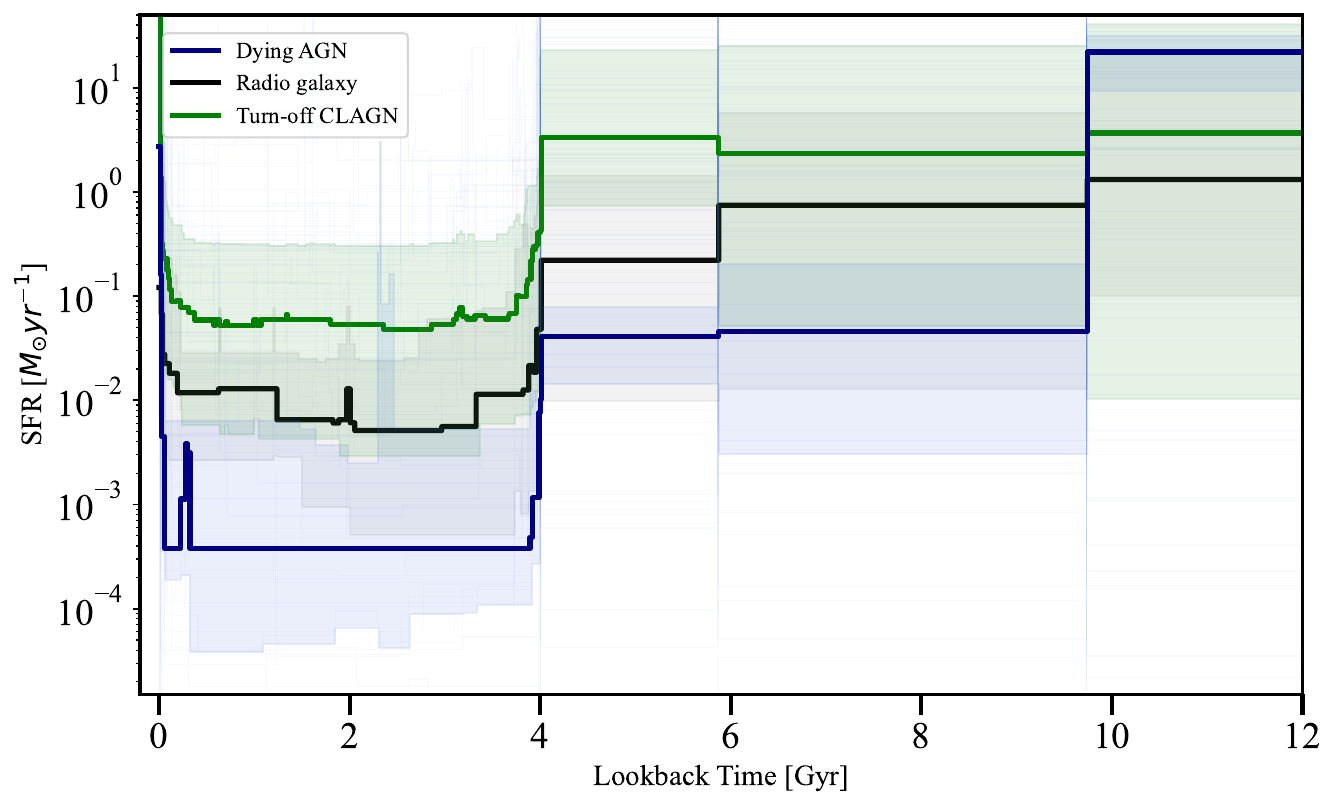}
\caption{Combined star formation histories for different samples. The mean and 25th–75th percentile are plotted in line and shaded region.}
\label{pic:sfh}
\end{figure}

\section{Discussion} \label{sec:dis}
\subsection{Sample properties and selection effects}

{From a parent sample of 15,300 SDSS radio-loud AGNs, we selected 17 dying AGN candidates and 43 rising AGN candidates as significant outliers of the established log $L$(\oiii\,)-log $L_{\rm R}$ relation as detailed in \autoref{tab:sample_reduction}. }

{Multiwavelength observations imply that our dying AGN candidates might indeed be in a dying process of the AGN evolution. The log $L$(\oiii\,)-log $L_{\rm R}$ relation is more similar to that of LEG from the 3CR sample \citep[see \autoref{pic:OIII_Lradio_all}; ][]{2010A&A...509A...6B}.  Most of the sources (13/17) are located at the LINER region of BPT diagram and 3 sources are at the composite region (see the first panel of \autoref{pic:BPT}). All the dying AGN candidates exhibit galaxy-like MIR color \citep[W1 $-$ W2 $<$ 0.8; e.g.,][]{2012ApJ...753...30S} as shown in \autoref{pic:wisecolor}. They also exhibit much lower ratio of $L_{\rm MIR}$/$L_{\rm R}$ in \autoref{pic:radiowiselum}, indicating a lack of the hot ($\sim 1000$ K) dust emission characteristic of an AGN torus. These dying AGN candidates have systematically lower bolometric Eddington ratio ($<$-3) compared to rising AGN candidates and normal radio galaxies (see \autoref{pic:LbolMbhLedd}). The combined star formation history analysis also shows that the star-forming rate over the lookback time is much lower compared to radio galaxies and turn-off CLAGNs, as shown in \autoref{pic:sfh}. 
 } 


{It should be noted that our selection of dying AGN candidates from radio galaxies is not complete.} The star formation activity might contribute to the strength of \oiii\, lines, especially for the composite objects \citep{2014ARA&A..52..589H}. In order to ensure the reliability of \oiii\, lines, we require that the SNR of \oiii\, flux is larger than 5, which limits the detection of dying AGN due to the sensitivity of the SDSS spectrum. It might also miss the fainter AGNs or even ``dead AGNs'' with weaker \oiii\, emission and quenched nuclear activity. The Dark Energy Spectroscopic Instrument \citep[DESI;][]{2016arXiv161100036D} has much higher quality spectra for fainter targets and much more spectra than SDSS, which would allow us to search for dying AGNs that faded even more with dimmer host galaxy light. A more complete and pure sample of dying AGNs can be obtained with DESI spectra, which can help us carry out more robust statistical studies on the populations of dying AGNs and constrain the episodic quasar lifetime among galaxies \citep[duty cycle; e.g.,][]{2021ApJ...921...70S}. 

As for the radio band, 10 dying AGN candidates are selected by LoTSS thanks to its high sensitivity, which helps us search for dying AGN candidates at the dim end of low-frequency radio luminosity. 6 and 1 candidates are selected by TGSS and GLEAM surveys. On the other hand, the method only selects radio galaxies with a significant radio luminosity from past activity, which may not represent all fading/dying AGN pathways \citep[e.g., radio-quiet AGNs; ][]{2020ApJ...905...29E}. {In future studies, we would like to perform a systematic search for dying AGNs starting with an AGN/QSO sample, like the Million Quasars (Milliquas) catalog \citep{2023OJAp....6E..49F} and the unified all-sky CatGlobe QSO catalog  \citep{2025ApJS..279...54F}.}

\subsection{Evolutionary sequence for dying AGNs}

The state of our dying AGN candidates is well indicated by the multi-scale component and BPT diagnostics. 

{All the dying AGN candidates exhibit galaxy-like MIR color \citep[W1 $-$ W2 $<$ 0.8; e.g.,][]{2012ApJ...753...30S}, though these dying AGN candidates show wider distribution of  W2 $-$ W3  and W3 $-$ W4, as shown in \autoref{pic:wisecolor}. Our dying AGN candidates, which still show some level of gas excitation, may represent an earlier phase where the nuclear ionizing source has recently dropped but has not fully vanished. During the quenching process of nuclear activity, the innermost emission from hot dust ($L_{\rm W1}$ and $L_{\rm W2}$) declines first. There could still be remnants of emission from hot/warm dust, which could explain their broader distribution in MIR colors. The extremely low level of gas excitation and much lower radio core luminosity for relic galaxies \citep[like 3C028, 3C 314.1 and 3C148; see][]{2011A&A...527L...2C} }strongly supports the interpretation that their nuclear activity has essentially ceased. The relic AGNs should be a later stage of dying AGNs with a low level of gas excitation and much lower luminosity in both the MIR and radio bands. The similar but still relatively low $L_{\rm W3}$ and $L_{\rm W4}$ in dying AGNs might be attributed to the warm ($\sim 200$ K) and cooler ($\sim 70-100$ K) dust in the outer part of torus \citep[e.g.,][]{2021ApJ...912..126L}, the diffuse interstellar medium, or in star-forming regions.

The dichotomy between dying AGN candidates and normal radio galaxies might trace an evolutionary sequence in the decline/shutdown of AGN activity. For a source with newborn jets gradually evolving to radio galaxies and quenching into a fading AGN and eventually a dying/relic AGN, it might experience an evolutionary sequence from a rising AGN to a normal radio galaxy, then a non-relic AGN to a relic AGN, and finally into the dead AGN phase over a long evolutionary timescale. In a short intermediate state, sources could experience a transition from AGN-like to galaxy-like MIR color, which occurs in the turn-off CLAGNs on timescales of years \citep[e.g.,][]{2020ApJ...889...46S,2022ApJ...927..227L}, which could be associated with the accretion state transition \citep[][]{2018MNRAS.480.3898N}.

\subsection{Star-forming and AGN feedback}
The analysis for the stellar populations of host galaxies offers crucial context for the AGN's duty cycle and its connection to AGN's nuclear activity. The dying AGN candidates follow the $M_{\rm BH}- M_{*}$ scaling relation from \citet{2020ARA&A..58..257G}, which supports the coevolution scenario of SMBH and its host galaxy. The distribution of the specific star-forming rate of the dying AGN candidates does not differ from that of normal radio galaxies we selected as a control sample (see \autoref{pic:sfr}). The samples we investigate all show a recovered combined star-forming activity in the recent Myrs as shown in \autoref{pic:sfh}. These results imply that the overall star-forming activity is similar and not significantly influenced by the recent AGN activity. 

Both the dying AGNs and turn-off CLAGNs experience a decline in nuclear activity, but on different timescales. There are controversial discussions about the association between the nuclear activity in CLAGNs and its host-galaxy properties \citep[e.g.,][]{2020MNRAS.498.3985Y,2021ApJ...907L..21D,2021ApJ...915...63L,2022ApJ...926..184J,2023ApJ...956..137W,2025ApJ...989..101V,2025RNAAS...9..245A,2025arXiv251107532Z}. \citet{2025ApJ...989..101V} performed a systematic analysis of star formation history of CLAGN host galaxies with \texttt{Prospector}. CLAGN have similar star-forming properties to the host galaxies of Seyferts. There are no significant differences between turn-on and turn-off CLAGNs, which suggests that CLAGN state transition on timescales of months to years is not correlated with the star formation history on a larger scale of host galaxies \citep{2025ApJ...989..101V}. Instead, the changing-look phenomena could be attributed to the accretion rate variation in the nuclear-scale \citep[e.g.,][]{2018MNRAS.480.3898N,2024A&A...683A.131V}. 

The turn-off CLAGNs have significant higher sSFR, which might be caused by the contribution from the AGN emission with broad lines. A systematic increase of 0.89 dex in recovered SFR for the broad-line spectrum compared to the narrow-line spectrum is found \citep[][]{2025ApJ...989..101V}. This hinders the direct comparison between turn-off CLAGNs and dying AGNs, which might be alleviated by only using the dim state spectra \citep[e.g.,][]{2022ApJ...926..184J} with higher quality spectroscopic observations. It should be noted that the star-forming rates for a large fraction ($\sim$ 1/3) of sources are not well constrained with SDSS spectra. The broadband SED fitting with multi-wavelength and photometric data could further confirm their nature and better constrain the star-forming rate with other tools \citep[e.g., CIGALE; ][]{2019A&A...622A.103B,2022ApJ...927..192Y} in the future.

\section{Conclusion} \label{sec:con}

Utilizing the low-frequency radio data from three different radio surveys and optical \oiii\, data from SDSS, we perform a systematic search for dying AGNs from a sample of radio galaxies. { We find 43 rising AGNs and 17 dying AGN candidates based on the scaling relation between \oiii\, luminosity and low-frequency radio luminosity. The multiwavelength observations support these dying AGN candidates are in a lower level of accretion state and may transit into the state like the known dying AGNs, relic AGNs, and eventually ``dead'' AGNs following an evolutionary sequence.}


\begin{acknowledgements}

We thank Maggie Verrico for her help in performing star-formation history fitting with \texttt{Prospector}. We are thankful for the support of the National Science Foundation of China (12133001) and the National Key R \& D Program of China (2025YFA1614101). 


This publication makes use of data products from LOFAR, which is the Low Frequency Array designed and constructed by ASTRON.  LOFAR data products were provided by the LOFAR Surveys Key Science project (LSKSP; \url{https://lofar-surveys.org/}).

We thank the staff of the GMRT that made these observations possible. GMRT is run by the National Centre for Radio Astrophysics of the Tata Institute of Fundamental Research.

This publication makes use of data obtained from Inyarrimanha Ilgari Bundara / the Murchison Radio-astronomy Observatory.

This publication makes use of data products from the Wide-field Infrared Survey Explorer and NEOWISE, which is funded by the National Aeronautics and Space Administration. This research has made use of data products from the Sloan Digital Sky Survey (SDSS, \url{www.sdss.org}), and NASA/IPAC  EXTRAGALACTIC  DATABASE (NED, \url{https://ned.ipac.caltech.edu/}). 
\end{acknowledgements}

%
%
\bibliographystyle{aa}
\bibliography{refdyingAGN.bib}

\begin{thebibliography}{93}
\expandafter\ifx\csname natexlab\endcsname\relax\def\natexlab#1{#1}\fi

\bibitem[{{Abazajian} {et~al.}(2009){Abazajian}, {Adelman-McCarthy},
  {Ag{\"u}eros}, {Allam}, {Allende Prieto}, {An}, {Anderson}, {Anderson},
  {Annis}, {Bahcall}, {Bailer-Jones}, {Barentine}, {Bassett}, {Becker},
  {Beers}, {Bell}, {Belokurov}, {Berlind}, {Berman}, {Bernardi}, {Bickerton},
  {Bizyaev}, {Blakeslee}, {Blanton}, {Bochanski}, {Boroski}, {Brewington},
  {Brinchmann}, {Brinkmann}, {Brunner}, {Budav{\'a}ri}, {Carey}, {Carliles},
  {Carr}, {Castander}, {Cinabro}, {Connolly}, {Csabai}, {Cunha}, {Czarapata},
  {Davenport}, {de Haas}, {Dilday}, {Doi}, {Eisenstein}, {Evans}, {Evans},
  {Fan}, {Friedman}, {Frieman}, {Fukugita}, {G{\"a}nsicke}, {Gates},
  {Gillespie}, {Gilmore}, {Gonzalez}, {Gonzalez}, {Grebel}, {Gunn},
  {Gy{\"o}ry}, {Hall}, {Harding}, {Harris}, {Harvanek}, {Hawley}, {Hayes},
  {Heckman}, {Hendry}, {Hennessy}, {Hindsley}, {Hoblitt}, {Hogan}, {Hogg},
  {Holtzman}, {Hyde}, {Ichikawa}, {Ichikawa}, {Im}, {Ivezi{\'c}}, {Jester},
  {Jiang}, {Johnson}, {Jorgensen}, {Juri{\'c}}, {Kent}, {Kessler}, {Kleinman},
  {Knapp}, {Konishi}, {Kron}, {Krzesinski}, {Kuropatkin}, {Lampeitl},
  {Lebedeva}, {Lee}, {Lee}, {French Leger}, {L{\'e}pine}, {Li}, {Lima}, {Lin},
  {Long}, {Loomis}, {Loveday}, {Lupton}, {Magnier}, {Malanushenko},
  {Malanushenko}, {Mandelbaum}, {Margon}, {Marriner}, {Mart{\'\i}nez-Delgado},
  {Matsubara}, {McGehee}, {McKay}, {Meiksin}, {Morrison}, {Mullally}, {Munn},
  {Murphy}, {Nash}, {Nebot}, {Neilsen}, {Newberg}, {Newman}, {Nichol},
  {Nicinski}, {Nieto-Santisteban}, {Nitta}, {Okamura}, {Oravetz}, {Ostriker},
  {Owen}, {Padmanabhan}, {Pan}, {Park}, {Pauls}, {Peoples}, {Percival}, {Pier},
  {Pope}, {Pourbaix}, {Price}, {Purger}, {Quinn}, {Raddick}, {Re Fiorentin},
  {Richards}, {Richmond}, {Riess}, {Rix}, {Rockosi}, {Sako}, {Schlegel},
  {Schneider}, {Scholz}, {Schreiber}, {Schwope}, {Seljak}, {Sesar}, {Sheldon},
  {Shimasaku}, {Sibley}, {Simmons}, {Sivarani}, {Allyn Smith}, {Smith},
  {Smol{\v{c}}i{\'c}}, {Snedden}, {Stebbins}, {Steinmetz}, {Stoughton},
  {Strauss}, {SubbaRao}, {Suto}, {Szalay}, {Szapudi}, {Szkody}, {Tanaka},
  {Tegmark}, {Teodoro}, {Thakar}, {Tremonti}, {Tucker}, {Uomoto}, {Vanden
  Berk}, {Vandenberg}, {Vidrih}, {Vogeley}, {Voges}, {Vogt}, {Wadadekar},
  {Watters}, {Weinberg}, {West}, {White}, {Wilhite}, {Wonders}, {Yanny}, \&
  {Yocum}}]{2009ApJS..182..543A}
{Abazajian}, K.~N., {Adelman-McCarthy}, J.~K., {Ag{\"u}eros}, M.~A., {et~al.}
  2009, \apjs, 182, 543

\bibitem[{{Agrawal} {et~al.}(2025){Agrawal}, {Verrico}, \&
  {French}}]{2025RNAAS...9..245A}
{Agrawal}, T., {Verrico}, M.~E., \& {French}, K.~D. 2025, Research Notes of the
  American Astronomical Society, 9, 245

\bibitem[{{Antonucci}(1993)}]{1993ARA&A..31..473A}
{Antonucci}, R. 1993, \araa, 31, 473

\bibitem[{{Bae} {et~al.}(2017){Bae}, {Woo}, {Karouzos}, {Gallo}, {Flohic},
  {Shen}, \& {Yoon}}]{2017ApJ...837...91B}
{Bae}, H.-J., {Woo}, J.-H., {Karouzos}, M., {et~al.} 2017, \apj, 837, 91

\bibitem[{{Baldwin} {et~al.}(1981){Baldwin}, {Phillips}, \&
  {Terlevich}}]{1981PASP...93....5B}
{Baldwin}, J.~A., {Phillips}, M.~M., \& {Terlevich}, R. 1981, \pasp, 93, 5

\bibitem[{{Becker} {et~al.}(1995){Becker}, {White}, \&
  {Helfand}}]{1995ApJ...450..559B}
{Becker}, R.~H., {White}, R.~L., \& {Helfand}, D.~J. 1995, \apj, 450, 559

\bibitem[{{Bell} {et~al.}(2003){Bell}, {McIntosh}, {Katz}, \&
  {Weinberg}}]{2003ApJS..149..289B}
{Bell}, E.~F., {McIntosh}, D.~H., {Katz}, N., \& {Weinberg}, M.~D. 2003, \apjs,
  149, 289

\bibitem[{{Best} \& {Heckman}(2012)}]{2012MNRAS.421.1569B}
{Best}, P.~N. \& {Heckman}, T.~M. 2012, \mnras, 421, 1569

\bibitem[{{Best} {et~al.}(2005){Best}, {Kauffmann}, {Heckman}, \&
  {Ivezi{\'c}}}]{2005MNRAS.362....9B}
{Best}, P.~N., {Kauffmann}, G., {Heckman}, T.~M., \& {Ivezi{\'c}}, {\v{Z}}.
  2005, \mnras, 362, 9

\bibitem[{{Boquien} {et~al.}(2019){Boquien}, {Burgarella}, {Roehlly}, {Buat},
  {Ciesla}, {Corre}, {Inoue}, \& {Salas}}]{2019A&A...622A.103B}
{Boquien}, M., {Burgarella}, D., {Roehlly}, Y., {et~al.} 2019, \aap, 622, A103

\bibitem[{{Buttiglione} {et~al.}(2010){Buttiglione}, {Capetti}, {Celotti},
  {Axon}, {Chiaberge}, {Macchetto}, \& {Sparks}}]{2010A&A...509A...6B}
{Buttiglione}, S., {Capetti}, A., {Celotti}, A., {et~al.} 2010, \aap, 509, A6

\bibitem[{{Cackett} {et~al.}(2021){Cackett}, {Bentz}, \&
  {Kara}}]{2021iSci...24j2557C}
{Cackett}, E.~M., {Bentz}, M.~C., \& {Kara}, E. 2021, iScience, 24, 102557

\bibitem[{{Capetti} {et~al.}(2011){Capetti}, {Buttiglione}, {Axon}, {Robinson},
  {Celotti}, {Baldi}, {Chiaberge}, {Macchetto}, \&
  {Sparks}}]{2011A&A...527L...2C}
{Capetti}, A., {Buttiglione}, S., {Axon}, D.~J., {et~al.} 2011, \aap, 527, L2

\bibitem[{{Casey} {et~al.}(2026){Casey}, {Hickox}, {Cohn}, {Cleri},
  {Comerford}, {French}, {Jaison}, {Mezcua}, {Riffel}, {Wylezalek}, \&
  et~al.}]{2026arXiv261107028C}
{Casey}, Q.~O., {Hickox}, R.~C., {Cohn}, J.~H., {et~al.} 2026, arXiv e-prints,
  arXiv:2611.07028

\bibitem[{{Chen} {et~al.}(2020){Chen}, {Ichikawa}, {Noda}, {Kawamuro},
  {Kawaguchi}, {Toba}, \& {Akiyama}}]{2020ApJ...905L...2C}
{Chen}, X., {Ichikawa}, K., {Noda}, H., {et~al.} 2020, \apjl, 905, L2

\bibitem[{{Condon}(1992)}]{condon92}
{Condon}, J.~J. 1992, \araa, 30, 575

\bibitem[{{Condon} {et~al.}(1998){Condon}, {Cotton}, {Greisen}, {Yin},
  {Perley}, {Taylor}, \& {Broderick}}]{1998AJ....115.1693C}
{Condon}, J.~J., {Cotton}, W.~D., {Greisen}, E.~W., {et~al.} 1998, \aj, 115,
  1693

\bibitem[{{Dabhade} {et~al.}(2023){Dabhade}, {Saikia}, \&
  {Mahato}}]{2023JApA...44...13D}
{Dabhade}, P., {Saikia}, D.~J., \& {Mahato}, M. 2023, Journal of Astrophysics
  and Astronomy, 44, 13

\bibitem[{{DESI Collaboration} {et~al.}(2016){DESI Collaboration}, {Aghamousa},
  {Aguilar}, {Ahlen}, {Alam}, {Allen}, {Allende Prieto}, {Annis}, {Bailey},
  {Balland}, {Ballester}, {Baltay}, {Beaufore}, {Bebek}, {Beers}, {Bell},
  {Bernal}, {Besuner}, {Beutler}, {Blake}, {Bleuler}, {Blomqvist}, {Blum},
  {Bolton}, {Briceno}, {Brooks}, {Brownstein}, {Buckley-Geer}, {Burden},
  {Burtin}, {Busca}, {Cahn}, {Cai}, {Cardiel-Sas}, {Carlberg}, {Carton},
  {Casas}, {Castander}, {Cervantes-Cota}, {Claybaugh}, {Close}, {Coker},
  {Cole}, {Comparat}, {Cooper}, {Cousinou}, {Crocce}, {Cuby}, {Cunningham},
  {Davis}, {Dawson}, {de la Macorra}, {De Vicente}, {Delubac}, {Derwent},
  {Dey}, {Dhungana}, {Ding}, {Doel}, {Duan}, {Ealet}, {Edelstein},
  {Eftekharzadeh}, {Eisenstein}, {Elliott}, {Escoffier}, {Evatt}, {Fagrelius},
  {Fan}, {Fanning}, {Farahi}, {Farihi}, {Favole}, {Feng}, {Fernandez},
  {Findlay}, {Finkbeiner}, {Fitzpatrick}, {Flaugher}, {Flender}, {Font-Ribera},
  {Forero-Romero}, {Fosalba}, {Frenk}, {Fumagalli}, {Gaensicke}, {Gallo},
  {Garcia-Bellido}, {Gaztanaga}, {Pietro Gentile Fusillo}, {Gerard},
  {Gershkovich}, {Giannantonio}, {Gillet}, {Gonzalez-de-Rivera},
  {Gonzalez-Perez}, {Gott}, {Graur}, {Gutierrez}, {Guy}, {Habib}, {Heetderks},
  {Heetderks}, {Heitmann}, {Hellwing}, {Herrera}, {Ho}, {Holland}, {Honscheid},
  {Huff}, {Hutchinson}, {Huterer}, {Hwang}, {Illa Laguna}, {Ishikawa},
  {Jacobs}, {Jeffrey}, {Jelinsky}, {Jennings}, {Jiang}, {Jimenez}, {Johnson},
  {Joyce}, {Jullo}, {Juneau}, {Kama}, {Karcher}, {Karkar}, {Kehoe}, {Kennamer},
  {Kent}, {Kilbinger}, {Kim}, {Kirkby}, {Kisner}, {Kitanidis}, {Kneib},
  {Koposov}, {Kovacs}, {Koyama}, {Kremin}, {Kron}, {Kronig}, {Kueter-Young},
  {Lacey}, {Lafever}, {Lahav}, {Lambert}, {Lampton}, {Landriau}, {Lang},
  {Lauer}, {Le Goff}, {Le Guillou}, {Le Van Suu}, {Lee}, {Lee}, {Leitner},
  {Lesser}, {Levi}, {L'Huillier}, {Li}, {Liang}, {Lin}, {Linder}, {Loebman},
  {Luki{\'c}}, {Ma}, {MacCrann}, {Magneville}, {Makarem}, {Manera}, {Manser},
  {Marshall}, {Martini}, {Massey}, {Matheson}, {McCauley}, {McDonald},
  {McGreer}, {Meisner}, {Metcalfe}, {Miller}, {Miquel}, {Moustakas}, {Myers},
  {Naik}, {Newman}, {Nichol}, {Nicola}, {Nicolati da Costa}, {Nie}, {Niz},
  {Norberg}, {Nord}, {Norman}, {Nugent}, {O'Brien}, {Oh}, \&
  {Olsen}}]{2016arXiv161100036D}
{DESI Collaboration}, {Aghamousa}, A., {Aguilar}, J., {et~al.} 2016, arXiv
  e-prints, arXiv:1611.00036

\bibitem[{{Dodd} {et~al.}(2021){Dodd}, {Law-Smith}, {Auchettl}, {Ramirez-Ruiz},
  \& {Foley}}]{2021ApJ...907L..21D}
{Dodd}, S.~A., {Law-Smith}, J. A.~P., {Auchettl}, K., {Ramirez-Ruiz}, E., \&
  {Foley}, R.~J. 2021, \apjl, 907, L21

\bibitem[{{Dutta} {et~al.}(2026){Dutta}, {Singh}, {Chandra}, {Wadadekar},
  {Taylor}, {Vaccari}, {Marchetti}, {Jarvis}, {Hale}, {Randriamampandry}, \&
  et~al.}]{2026MNRAS.550g1328D}
{Dutta}, S., {Singh}, V., {Chandra}, C.~H.~I., {et~al.} 2026, \mnras, 550,
  stag1328

\bibitem[{{Esparza-Arredondo} {et~al.}(2020){Esparza-Arredondo},
  {Osorio-Clavijo}, {Gonz{\'a}lez-Mart{\'\i}n}, {Victoria-Ceballos},
  {Haro-Corzo}, {Reyes-Amador}, {L{\'o}pez-S{\'a}nchez}, \&
  {Pasetto}}]{2020ApJ...905...29E}
{Esparza-Arredondo}, D., {Osorio-Clavijo}, N., {Gonz{\'a}lez-Mart{\'\i}n}, O.,
  {et~al.} 2020, \apj, 905, 29

\bibitem[{{Fabian} {et~al.}(2015){Fabian}, {Lohfink}, {Kara}, {Parker},
  {Vasudevan}, \& {Reynolds}}]{2015MNRAS.451.4375F}
{Fabian}, A.~C., {Lohfink}, A., {Kara}, E., {et~al.} 2015, \mnras, 451, 4375

\bibitem[{{Fan}(2024)}]{2024ApJ...966...53F}
{Fan}, X.-L. 2024, \apj, 966, 53

\bibitem[{{Fan} \& {Wu}(2018)}]{2018ApJ...869..133F}
{Fan}, X.-L. \& {Wu}, Q. 2018, \apj, 869, 133

\bibitem[{{Fan} \& {Wu}(2019)}]{2019ApJ...879..107F}
{Fan}, X.-L. \& {Wu}, Q. 2019, \apj, 879, 107

\bibitem[{{Fanaroff} \& {Riley}(1974)}]{1974MNRAS.167P..31F}
{Fanaroff}, B.~L. \& {Riley}, J.~M. 1974, \mnras, 167, 31P

\bibitem[{{Flesch}(2023)}]{2023OJAp....6E..49F}
{Flesch}, E.~W. 2023, The Open Journal of Astrophysics, 6, 49

\bibitem[{{French} {et~al.}(2023){French}, {Earl}, {Novack}, {Pardasani},
  {Pillai}, {Tripathi}, \& {Verrico}}]{2023ApJ...950..153F}
{French}, K.~D., {Earl}, N., {Novack}, A.~B., {et~al.} 2023, \apj, 950, 153

\bibitem[{{Fu} {et~al.}(2025){Fu}, {Wu}, {Bouwens}, {Caputi}, {Pang}, {Zhu},
  {Yang}, {Qin}, {Wang}, {Wolf}, \& et~al.}]{2025ApJS..279...54F}
{Fu}, Y., {Wu}, X.-B., {Bouwens}, R.~J., {et~al.} 2025, \apjs, 279, 54

\bibitem[{{Garc{\'\i}a-Bernete} {et~al.}(2022){Garc{\'\i}a-Bernete},
  {Gonz{\'a}lez-Mart{\'\i}n}, {Ramos Almeida}, {Alonso-Herrero},
  {Mart{\'\i}nez-Paredes}, {Ward}, {Roche}, {Acosta-Pulido},
  {L{\'o}pez-Rodr{\'\i}guez}, {Rigopoulou}, \& et~al.}]{2022A&A...667A.140G}
{Garc{\'\i}a-Bernete}, I., {Gonz{\'a}lez-Mart{\'\i}n}, O., {Ramos Almeida}, C.,
  {et~al.} 2022, \aap, 667, A140

\bibitem[{{Greene} {et~al.}(2020){Greene}, {Strader}, \&
  {Ho}}]{2020ARA&A..58..257G}
{Greene}, J.~E., {Strader}, J., \& {Ho}, L.~C. 2020, \araa, 58, 257

\bibitem[{{Grimes} {et~al.}(2004){Grimes}, {Rawlings}, \&
  {Willott}}]{2004MNRAS.349..503G}
{Grimes}, J.~A., {Rawlings}, S., \& {Willott}, C.~J. 2004, \mnras, 349, 503

\bibitem[{{Haardt} \& {Maraschi}(1991)}]{1991ApJ...380L..51H}
{Haardt}, F. \& {Maraschi}, L. 1991, \apjl, 380, L51

\bibitem[{{Heckman} \& {Best}(2014)}]{2014ARA&A..52..589H}
{Heckman}, T.~M. \& {Best}, P.~N. 2014, \araa, 52, 589

\bibitem[{{Heckman} {et~al.}(2004){Heckman}, {Kauffmann}, {Brinchmann},
  {Charlot}, {Tremonti}, \& {White}}]{2004ApJ...613..109H}
{Heckman}, T.~M., {Kauffmann}, G., {Brinchmann}, J., {et~al.} 2004, \apj, 613,
  109

\bibitem[{{Hickox} \& {Alexander}(2018)}]{2018ARA&A..56..625H}
{Hickox}, R.~C. \& {Alexander}, D.~M. 2018, \araa, 56, 625

\bibitem[{{Hurley-Walker} {et~al.}(2017){Hurley-Walker}, {Callingham},
  {Hancock}, {Franzen}, {Hindson}, {Kapi{\'n}ska}, {Morgan}, {Offringa},
  {Wayth}, {Wu}, {Zheng}, {Murphy}, {Bell}, {Dwarakanath}, {For}, {Gaensler},
  {Johnston-Hollitt}, {Lenc}, {Procopio}, {Staveley-Smith}, {Ekers}, {Bowman},
  {Briggs}, {Cappallo}, {Deshpande}, {Greenhill}, {Hazelton}, {Kaplan},
  {Lonsdale}, {McWhirter}, {Mitchell}, {Morales}, {Morgan}, {Oberoi}, {Ord},
  {Prabu}, {Shankar}, {Srivani}, {Subrahmanyan}, {Tingay}, {Webster},
  {Williams}, \& {Williams}}]{2017MNRAS.464.1146H}
{Hurley-Walker}, N., {Callingham}, J.~R., {Hancock}, P.~J., {et~al.} 2017,
  \mnras, 464, 1146

\bibitem[{{Ichikawa} {et~al.}(2019{\natexlab{a}}){Ichikawa}, {Kawamuro},
  {Shidatsu}, {Ricci}, {Bae}, {Matsuoka}, {Shin}, {Toba}, {Ueda}, \&
  {Ueda}}]{2019ApJ...883L..13I}
{Ichikawa}, K., {Kawamuro}, T., {Shidatsu}, M., {et~al.} 2019{\natexlab{a}},
  \apjl, 883, L13

\bibitem[{{Ichikawa} {et~al.}(2019{\natexlab{b}}){Ichikawa}, {Ueda}, {Bae},
  {Kawamuro}, {Matsuoka}, {Toba}, \& {Shidatsu}}]{2019ApJ...870...65I}
{Ichikawa}, K., {Ueda}, J., {Bae}, H.-J., {et~al.} 2019{\natexlab{b}}, \apj,
  870, 65

\bibitem[{{Intema} {et~al.}(2017){Intema}, {Jagannathan}, {Mooley}, \&
  {Frail}}]{2017A&A...598A..78I}
{Intema}, H.~T., {Jagannathan}, P., {Mooley}, K.~P., \& {Frail}, D.~A. 2017,
  \aap, 598, A78

\bibitem[{{Jin} {et~al.}(2022){Jin}, {Wu}, \& {Feng}}]{2022ApJ...926..184J}
{Jin}, J.-J., {Wu}, X.-B., \& {Feng}, X.-T. 2022, \apj, 926, 184

\bibitem[{{Johnson} {et~al.}(2021){Johnson}, {Leja}, {Conroy}, \&
  {Speagle}}]{2021ApJS..254...22J}
{Johnson}, B.~D., {Leja}, J., {Conroy}, C., \& {Speagle}, J.~S. 2021, \apjs,
  254, 22

\bibitem[{{Kauffmann} {et~al.}(2003){Kauffmann}, {Heckman}, {Tremonti},
  {Brinchmann}, {Charlot}, {White}, {Ridgway}, {Brinkmann}, {Fukugita}, {Hall},
  {Ivezi{\'c}}, {Richards}, \& {Schneider}}]{2003MNRAS.346.1055K}
{Kauffmann}, G., {Heckman}, T.~M., {Tremonti}, C., {et~al.} 2003, \mnras, 346,
  1055

\bibitem[{{Kawamuro} {et~al.}(2017){Kawamuro}, {Schirmer}, {Turner}, {Davies},
  \& {Ichikawa}}]{2017ApJ...848...42K}
{Kawamuro}, T., {Schirmer}, M., {Turner}, J. E.~H., {Davies}, R.~L., \&
  {Ichikawa}, K. 2017, \apj, 848, 42

\bibitem[{{Keel} {et~al.}(2012){Keel}, {Lintott}, {Schawinski}, {Bennert},
  {Thomas}, {Manning}, {Chojnowski}, {van Arkel}, \&
  {Lynn}}]{2012AJ....144...66K}
{Keel}, W.~C., {Lintott}, C.~J., {Schawinski}, K., {et~al.} 2012, \aj, 144, 66

\bibitem[{{Kennicutt} \& {Evans}(2012)}]{2012ARA&A..50..531K}
{Kennicutt}, R.~C. \& {Evans}, N.~J. 2012, \araa, 50, 531

\bibitem[{{Kewley} {et~al.}(2001){Kewley}, {Dopita}, {Sutherland}, {Heisler},
  \& {Trevena}}]{2001ApJ...556..121K}
{Kewley}, L.~J., {Dopita}, M.~A., {Sutherland}, R.~S., {Heisler}, C.~A., \&
  {Trevena}, J. 2001, \apj, 556, 121

\bibitem[{{Kormendy} \& {Ho}(2013)}]{2013ARA&A..51..511K}
{Kormendy}, J. \& {Ho}, L.~C. 2013, \araa, 51, 511

\bibitem[{{Koshida} {et~al.}(2014){Koshida}, {Minezaki}, {Yoshii}, {Kobayashi},
  {Sakata}, {Sugawara}, {Enya}, {Suganuma}, {Tomita}, {Aoki}, \&
  et~al.}]{2014ApJ...788..159K}
{Koshida}, S., {Minezaki}, T., {Yoshii}, Y., {et~al.} 2014, \apj, 788, 159

\bibitem[{{Laing} {et~al.}(1994){Laing}, {Jenkins}, {Wall}, \&
  {Unger}}]{1994ASPC...54..201L}
{Laing}, R.~A., {Jenkins}, C.~R., {Wall}, J.~V., \& {Unger}, S.~W. 1994, in
  Astronomical Society of the Pacific Conference Series, Vol.~54, The Physics
  of Active Galaxies, ed. G.~V. {Bicknell}, M.~A. {Dopita}, \& P.~J. {Quinn},
  201

\bibitem[{{Laing} {et~al.}(1983){Laing}, {Riley}, \&
  {Longair}}]{1983MNRAS.204..151L}
{Laing}, R.~A., {Riley}, J.~M., \& {Longair}, M.~S. 1983, \mnras, 204, 151

\bibitem[{{Legodi} {et~al.}(2026){Legodi}, {Venturi}, {Lal}, {Fanaroff},
  {Smirnov}, \& {Giacintucci}}]{2026MNRAS.551g1224L}
{Legodi}, P.~P., {Venturi}, T., {Lal}, D.~V., {et~al.} 2026, \mnras, 551,
  stag1224

\bibitem[{{Leja} {et~al.}(2017){Leja}, {Johnson}, {Conroy}, {van Dokkum}, \&
  {Byler}}]{2017ApJ...837..170L}
{Leja}, J., {Johnson}, B.~D., {Conroy}, C., {van Dokkum}, P.~G., \& {Byler}, N.
  2017, \apj, 837, 170

\bibitem[{{Lintott} {et~al.}(2008){Lintott}, {Schawinski}, {Slosar}, {Land},
  {Bamford}, {Thomas}, {Raddick}, {Nichol}, {Szalay}, {Andreescu}, {Murray}, \&
  {Vandenberg}}]{2008MNRAS.389.1179L}
{Lintott}, C.~J., {Schawinski}, K., {Slosar}, A., {et~al.} 2008, \mnras, 389,
  1179

\bibitem[{{Liu} {et~al.}(2021){Liu}, {Lira}, {Yao}, {Xu}, {Wang}, {Dong}, \&
  {Mart{\'\i}nez-Palomera}}]{2021ApJ...915...63L}
{Liu}, W.-J., {Lira}, P., {Yao}, S., {et~al.} 2021, \apj, 915, 63

\bibitem[{{Lonsdale} \& {MWA Collaboration}(2007)}]{2007AAS...211.1101L}
{Lonsdale}, C.~J. \& {MWA Collaboration}. 2007, in American Astronomical
  Society Meeting Abstracts, Vol. 211, American Astronomical Society Meeting
  Abstracts, 11.01

\bibitem[{{Lyu} {et~al.}(2022{\natexlab{a}}){Lyu}, {Wu}, {Yan}, {Yu}, \&
  {Liu}}]{2022ApJ...927..227L}
{Lyu}, B., {Wu}, Q., {Yan}, Z., {Yu}, W., \& {Liu}, H. 2022{\natexlab{a}},
  \apj, 927, 227

\bibitem[{{Lyu} {et~al.}(2022{\natexlab{b}}){Lyu}, {Alberts}, {Rieke}, \&
  {Rujopakarn}}]{2022ApJ...941..191L}
{Lyu}, J., {Alberts}, S., {Rieke}, G.~H., \& {Rujopakarn}, W.
  2022{\natexlab{b}}, \apj, 941, 191

\bibitem[{{Lyu} \& {Rieke}(2021)}]{2021ApJ...912..126L}
{Lyu}, J. \& {Rieke}, G.~H. 2021, \apj, 912, 126

\bibitem[{{Mateos} {et~al.}(2012){Mateos}, {Alonso-Herrero}, {Carrera},
  {Blain}, {Watson}, {Barcons}, {Braito}, {Severgnini}, {Donley}, \&
  {Stern}}]{2012MNRAS.426.3271M}
{Mateos}, S., {Alonso-Herrero}, A., {Carrera}, F.~J., {et~al.} 2012, \mnras,
  426, 3271

\bibitem[{{Mo} {et~al.}(2024){Mo}, {Chen}, {Zhang}, {Moiseev}, {Bizyaev},
  {Shi}, {Gu}, {Bao}, {Cao}, \& {Li}}]{2024MNRAS.529.4500M}
{Mo}, H., {Chen}, Y.-M., {Zhang}, Z.-Y., {et~al.} 2024, \mnras, 529, 4500

\bibitem[{{Morokuma} {et~al.}(2025){Morokuma}, {Schramm}, {Kawaguchi}, {Becerra
  Gonz{\'a}lez}, {Acosta-Pulido}, {Castro-Rodr{\'\i}guez}, {Morokuma-Matsui},
  {Koshida}, {Furusawa}, {Furusawa}, {Terai}, {Yoshida}, {Niinuma}, \&
  {Toba}}]{2025PASJ...77.1350M}
{Morokuma}, T., {Schramm}, M., {Kawaguchi}, T., {et~al.} 2025, \pasj, 77, 1350

\bibitem[{{Netzer}(2015)}]{Netzer2015}
{Netzer}, H. 2015, \araa, 53, 365

\bibitem[{{Noda} \& {Done}(2018)}]{2018MNRAS.480.3898N}
{Noda}, H. \& {Done}, C. 2018, \mnras, 480, 3898

\bibitem[{{Pflugradt} {et~al.}(2022){Pflugradt}, {Ichikawa}, {Akiyama},
  {Kokubo}, {Vijarnwannaluk}, {Noda}, \& {Chen}}]{2022ApJ...938...75P}
{Pflugradt}, J., {Ichikawa}, K., {Akiyama}, M., {et~al.} 2022, \apj, 938, 75

\bibitem[{{Rakshit} {et~al.}(2019){Rakshit}, {Johnson}, {Stalin}, {Gandhi}, \&
  {Hoenig}}]{2019MNRAS.483.2362R}
{Rakshit}, S., {Johnson}, A., {Stalin}, C.~S., {Gandhi}, P., \& {Hoenig}, S.
  2019, \mnras, 483, 2362

\bibitem[{{Ricci} \& {Trakhtenbrot}(2023)}]{2023NatAs...7.1282R}
{Ricci}, C. \& {Trakhtenbrot}, B. 2023, Nature Astronomy, 7, 1282

\bibitem[{{Saade} {et~al.}(2022){Saade}, {Brightman}, {Stern}, {Malkan}, \&
  {Garc{\'\i}a}}]{2022ApJ...936..162S}
{Saade}, M.~L., {Brightman}, M., {Stern}, D., {Malkan}, M.~A., \&
  {Garc{\'\i}a}, J.~A. 2022, \apj, 936, 162

\bibitem[{{Schawinski} {et~al.}(2007){Schawinski}, {Thomas}, {Sarzi},
  {Maraston}, {Kaviraj}, {Joo}, {Yi}, \& {Silk}}]{2007MNRAS.382.1415S}
{Schawinski}, K., {Thomas}, D., {Sarzi}, M., {et~al.} 2007, \mnras, 382, 1415

\bibitem[{{Schweizer} {et~al.}(2013){Schweizer}, {Seitzer}, {Kelson},
  {Villanueva}, \& {Walth}}]{2013ApJ...773..148S}
{Schweizer}, F., {Seitzer}, P., {Kelson}, D.~D., {Villanueva}, E.~V., \&
  {Walth}, G.~L. 2013, \apj, 773, 148

\bibitem[{{Shakura} \& {Sunyaev}(1973)}]{1973A&A....24..337S}
{Shakura}, N.~I. \& {Sunyaev}, R.~A. 1973, \aap, 24, 337

\bibitem[{{Shen}(2021)}]{2021ApJ...921...70S}
{Shen}, Y. 2021, \apj, 921, 70

\bibitem[{{Sheng} {et~al.}(2020){Sheng}, {Wang}, {Jiang}, {Ding}, {Cai}, {Guo},
  {Sun}, {Dou}, \& {Yang}}]{2020ApJ...889...46S}
{Sheng}, Z., {Wang}, T., {Jiang}, N., {et~al.} 2020, \apj, 889, 46

\bibitem[{{Shimwell} {et~al.}(2022){Shimwell}, {Hardcastle}, {Tasse}, {Best},
  {R{\"o}ttgering}, {Williams}, {Botteon}, {Drabent}, {Mechev}, {Shulevski},
  {van Weeren}, {Bester}, {Br{\"u}ggen}, {Brunetti}, {Callingham}, {Chy{\.z}y},
  {Conway}, {Dijkema}, {Duncan}, {de Gasperin}, {Hale}, {Haverkorn}, {Hugo},
  {Jackson}, {Mevius}, {Miley}, {Morabito}, {Morganti}, {Offringa}, {Oonk},
  {Rafferty}, {Sabater}, {Smith}, {Schwarz}, {Smirnov}, {O'Sullivan},
  {Vedantham}, {White}, {Albert}, {Alegre}, {Asabere}, {Bacon}, {Bonafede},
  {Bonnassieux}, {Brienza}, {Bilicki}, {Bonato}, {Calistro Rivera}, {Cassano},
  {Cochrane}, {Croston}, {Cuciti}, {Dallacasa}, {Danezi}, {Dettmar}, {Di
  Gennaro}, {Edler}, {En{\ss}lin}, {Emig}, {Franzen}, {Garc{\'\i}a-Vergara},
  {Grange}, {G{\"u}rkan}, {Hajduk}, {Heald}, {Heesen}, {Hoang}, {Hoeft},
  {Horellou}, {Iacobelli}, {Jamrozy}, {Jeli{\'c}}, {Kondapally}, {Kukreti},
  {Kunert-Bajraszewska}, {Magliocchetti}, {Mahatma}, {Ma{\l}ek}, {Mandal},
  {Massaro}, {Meyer-Zhao}, {Mingo}, {Mostert}, {Nair}, {Nakoneczny},
  {Nikiel-Wroczy{\'n}ski}, {Orr{\'u}}, {Pajdosz-{\'S}mierciak}, {Pasini},
  {Prandoni}, {van Piggelen}, {Rajpurohit}, {Retana-Montenegro}, {Riseley},
  {Rowlinson}, {Saxena}, {Schrijvers}, {Sweijen}, {Siewert}, {Timmerman},
  {Vaccari}, {Vink}, {West}, {Wo{\l}owska}, {Zhang}, \&
  {Zheng}}]{2022A&A...659A...1S}
{Shimwell}, T.~W., {Hardcastle}, M.~J., {Tasse}, C., {et~al.} 2022, \aap, 659,
  A1

\bibitem[{{Shimwell} {et~al.}(2019){Shimwell}, {Tasse}, {Hardcastle}, {Mechev},
  {Williams}, {Best}, {R{\"o}ttgering}, {Callingham}, {Dijkema}, {de Gasperin},
  {Hoang}, {Hugo}, {Mirmont}, {Oonk}, {Prandoni}, {Rafferty}, {Sabater},
  {Smirnov}, {van Weeren}, {White}, {Atemkeng}, {Bester}, {Bonnassieux},
  {Br{\"u}ggen}, {Brunetti}, {Chy{\.z}y}, {Cochrane}, {Conway}, {Croston},
  {Danezi}, {Duncan}, {Haverkorn}, {Heald}, {Iacobelli}, {Intema}, {Jackson},
  {Jamrozy}, {Jarvis}, {Lakhoo}, {Mevius}, {Miley}, {Morabito}, {Morganti},
  {Nisbet}, {Orr{\'u}}, {Perkins}, {Pizzo}, {Schrijvers}, {Smith}, {Vermeulen},
  {Wise}, {Alegre}, {Bacon}, {van Bemmel}, {Beswick}, {Bonafede}, {Botteon},
  {Bourke}, {Brienza}, {Calistro Rivera}, {Cassano}, {Clarke}, {Conselice},
  {Dettmar}, {Drabent}, {Dumba}, {Emig}, {En{\ss}lin}, {Ferrari}, {Garrett},
  {G{\'e}nova-Santos}, {Goyal}, {G{\"u}rkan}, {Hale}, {Harwood}, {Heesen},
  {Hoeft}, {Horellou}, {Jackson}, {Kokotanekov}, {Kondapally},
  {Kunert-Bajraszewska}, {Mahatma}, {Mahony}, {Mandal}, {McKean}, {Merloni},
  {Mingo}, {Miskolczi}, {Mooney}, {Nikiel-Wroczy{\'n}ski}, {O'Sullivan},
  {Quinn}, {Reich}, {Roskowi{\'n}ski}, {Rowlinson}, {Savini}, {Saxena},
  {Schwarz}, {Shulevski}, {Sridhar}, {Stacey}, {Urquhart}, {van der Wiel},
  {Varenius}, {Webster}, \& {Wilber}}]{2019A&A...622A...1S}
{Shimwell}, T.~W., {Tasse}, C., {Hardcastle}, M.~J., {et~al.} 2019, \aap, 622,
  A1

\bibitem[{{Stern} {et~al.}(2012){Stern}, {Assef}, {Benford}, {Blain}, {Cutri},
  {Dey}, {Eisenhardt}, {Griffith}, {Jarrett}, {Lake}, {Masci}, {Petty},
  {Stanford}, {Tsai}, {Wright}, {Yan}, {Harrison}, \&
  {Madsen}}]{2012ApJ...753...30S}
{Stern}, D., {Assef}, R.~J., {Benford}, D.~J., {et~al.} 2012, \apj, 753, 30

\bibitem[{{Suess} {et~al.}(2022){Suess}, {Leja}, {Johnson}, {Bezanson},
  {Greene}, {Kriek}, {Lower}, {Narayanan}, {Setton}, \&
  {Spilker}}]{2022ApJ...935..146S}
{Suess}, K.~A., {Leja}, J., {Johnson}, B.~D., {et~al.} 2022, \apj, 935, 146

\bibitem[{{Swarup} {et~al.}(1991){Swarup}, {Ananthakrishnan}, {Kapahi}, {Rao},
  {Subrahmanya}, \& {Kulkarni}}]{1991CSci...60...95S}
{Swarup}, G., {Ananthakrishnan}, S., {Kapahi}, V.~K., {et~al.} 1991, Current
  Science, 60, 95

\bibitem[{{Urry} \& {Padovani}(1995)}]{1995PASP..107..803U}
{Urry}, C.~M. \& {Padovani}, P. 1995, \pasp, 107, 803

\bibitem[{{van Haarlem} {et~al.}(2013){van Haarlem}, {Wise}, {Gunst}, {Heald},
  {McKean}, {Hessels}, {de Bruyn}, {Nijboer}, {Swinbank}, {Fallows}, \&
  et~al.}]{2013A&A...556A...2V}
{van Haarlem}, M.~P., {Wise}, M.~W., {Gunst}, A.~W., {et~al.} 2013, \aap, 556,
  A2

\bibitem[{{Veronese} {et~al.}(2024){Veronese}, {Vignali}, {Severgnini},
  {Matzeu}, \& {Cignoni}}]{2024A&A...683A.131V}
{Veronese}, S., {Vignali}, C., {Severgnini}, P., {Matzeu}, G.~A., \& {Cignoni},
  M. 2024, \aap, 683, A131

\bibitem[{{Verrico} {et~al.}(2025){Verrico}, {French}, {Suess}, {Agrawal},
  {Lanz}, {Luo}, {Patil}, {Rowlands}, {Shepherd}, \&
  {Skarbinski}}]{2025ApJ...989..101V}
{Verrico}, M.~E., {French}, K.~D., {Suess}, K.~A., {et~al.} 2025, \apj, 989,
  101

\bibitem[{{Wang} {et~al.}(2026){Wang}, {Wu}, {Yao}, {Lyu}, {Pang}, {Fu}, {Zhu},
  \& {Yang}}]{2026ApJ...997..100W}
{Wang}, H., {Wu}, X.-B., {Yao}, N., {et~al.} 2026, \apj, 997, 100

\bibitem[{{Wang} {et~al.}(2023){Wang}, {Zheng}, {Brink}, {Xu}, {Filippenko},
  {Gao}, {Xie}, \& {Wei}}]{2023ApJ...956..137W}
{Wang}, J., {Zheng}, W.~K., {Brink}, T.~G., {et~al.} 2023, \apj, 956, 137

\bibitem[{{Wayth} {et~al.}(2015){Wayth}, {Lenc}, {Bell}, {Callingham},
  {Dwarakanath}, {Franzen}, {For}, {Gaensler}, {Hancock}, {Hindson},
  {Hurley-Walker}, {Jackson}, {Johnston-Hollitt}, {Kapi{\'n}ska}, {McKinley},
  {Morgan}, {Offringa}, {Procopio}, {Staveley-Smith}, {Wu}, {Zheng}, {Trott},
  {Bernardi}, {Bowman}, {Briggs}, {Cappallo}, {Corey}, {Deshpande}, {Emrich},
  {Goeke}, {Greenhill}, {Hazelton}, {Kaplan}, {Kasper}, {Kratzenberg},
  {Lonsdale}, {Lynch}, {McWhirter}, {Mitchell}, {Morales}, {Morgan}, {Oberoi},
  {Ord}, {Prabu}, {Rogers}, {Roshi}, {Shankar}, {Srivani}, {Subrahmanyan},
  {Tingay}, {Waterson}, {Webster}, {Whitney}, {Williams}, \&
  {Williams}}]{2015PASA...32...25W}
{Wayth}, R.~B., {Lenc}, E., {Bell}, M.~E., {et~al.} 2015, \pasa, 32, e025

\bibitem[{{Whitaker} {et~al.}(2012){Whitaker}, {van Dokkum}, {Brammer}, \&
  {Franx}}]{2012ApJ...754L..29W}
{Whitaker}, K.~E., {van Dokkum}, P.~G., {Brammer}, G., \& {Franx}, M. 2012,
  \apjl, 754, L29

\bibitem[{{Wright} {et~al.}(2010){Wright}, {Eisenhardt}, {Mainzer}, {Ressler},
  {Cutri}, {Jarrett}, {Kirkpatrick}, {Padgett}, {McMillan}, {Skrutskie},
  {Stanford}, {Cohen}, {Walker}, {Mather}, {Leisawitz}, {Gautier}, {McLean},
  {Benford}, {Lonsdale}, {Blain}, {Mendez}, {Irace}, {Duval}, {Liu}, {Royer},
  {Heinrichsen}, {Howard}, {Shannon}, {Kendall}, {Walsh}, {Larsen}, {Cardon},
  {Schick}, {Schwalm}, {Abid}, {Fabinsky}, {Naes}, \&
  {Tsai}}]{2010AJ....140.1868W}
{Wright}, E.~L., {Eisenhardt}, P. R.~M., {Mainzer}, A.~K., {et~al.} 2010, \aj,
  140, 1868

\bibitem[{{Wu} {et~al.}(2020){Wu}, {Wu}, {Feng}, {Lu}, \&
  {Fan}}]{2020RAA....20..122W}
{Wu}, L.-H., {Wu}, Q.-W., {Feng}, J.-C., {Lu}, R.-S., \& {Fan}, X.-L. 2020,
  Research in Astronomy and Astrophysics, 20, 122

\bibitem[{{Yan} {et~al.}(2013){Yan}, {Donoso}, {Tsai}, {Stern}, {Assef},
  {Eisenhardt}, {Blain}, {Cutri}, {Jarrett}, {Stanford}, {Wright}, {Bridge}, \&
  {Riechers}}]{2013AJ....145...55Y}
{Yan}, L., {Donoso}, E., {Tsai}, C.-W., {et~al.} 2013, \aj, 145, 55

\bibitem[{{Yang} {et~al.}(2022){Yang}, {Boquien}, {Brandt}, {Buat},
  {Burgarella}, {Ciesla}, {Lehmer}, {Ma{\l}ek}, {Mountrichas}, {Papovich},
  {Pons}, {Stalevski}, {Theul{\'e}}, \& {Zhu}}]{2022ApJ...927..192Y}
{Yang}, G., {Boquien}, M., {Brandt}, W.~N., {et~al.} 2022, \apj, 927, 192

\bibitem[{{Yu} {et~al.}(2020){Yu}, {Shi}, {Chen}, {Chen}, {Li}, {Bing}, {Ge},
  {Riffel}, \& {Riffel}}]{2020MNRAS.498.3985Y}
{Yu}, X., {Shi}, Y., {Chen}, Y., {et~al.} 2020, \mnras, 498, 3985

\bibitem[{{Zeltyn} {et~al.}(2025){Zeltyn}, {Trakhtenbrot}, {Eracleous},
  {Anderson}, {Ricci}, {Merloni}, {Runnoe}, {Krumpe}, {Aird}, {Assef}, {Aydar},
  {Bauer}, {Brandt}, {Brownstein}, {Buchner}, {Chatterjee}, {Duffy},
  {Hern{\'a}ndez-Garc{\'\i}a}, {Hern{\'a}ndez-Toledo}, {Koekemoer}, {Morrison},
  {Negrete Pe{\~n}aloza}, {Salvato}, {Schneider}, {Shen}, \&
  {{\'S}niegowska}}]{2025arXiv251107532Z}
{Zeltyn}, G., {Trakhtenbrot}, B., {Eracleous}, M., {et~al.} 2025, arXiv
  e-prints, arXiv:2511.07532

\end{thebibliography}

\begin{appendix}
\begin{table*}
\centering
\scriptsize
\caption{Properties of 17 dying AGN candidates in this work.\label{tab:dying}}
\begin{tabular}{l cc cc ccc ccc}
\hline\hline
SDSS ID & R.A. & Dec. & Redshift & $F_{\rm radio}$  & \oiii & \hb  & $\sigma_{*}$ & Log($M_{*}$) & Log(SFR) &  Log(Z)\\ 
       & [deg] & [deg] &     &  [mJy] &    \multicolumn{2}{c}{[$10^{-17}$ erg s$^{-1}$ cm$^{-2}$]}    & [km s$^{-1}$] & [$M_{\odot}$]   & [$M_{\odot}$ yr$^{-1}$]  &  [$Z_{\odot}$]  \\

\hline
spec-0542-51993-0041 & 116.39888 & 33.96297 & 0.0625 & 293.29 $\pm$ 1.84 & 24.41 $\pm$ 4.57 & 19.85 $\pm$ 4.75 & 249.31 $\pm$ 4.47 & 11.10 & -3.45 & -0.43 \\
spec-0554-52000-0297 & 138.10451 & 53.69423 & 0.1006 & 945.80 $\pm$ 95.00 & 21.61 $\pm$ 3.30 & 8.46 $\pm$ 3.47 & 182.98 $\pm$ 9.74 & 11.20 & -1.39 & -0.58 \\
spec-0656-52148-0390 & 10.46027 & -9.30315 & 0.0554 & 524.50 $\pm$ 52.90 & 22.35 $\pm$ 2.94 & 26.72 $\pm$ 3.06 & 322.27 $\pm$ 13.48 & 10.62 & -1.05 & -0.42 \\
spec-0690-52261-0207 & 9.26712 & -1.15233 & 0.0735 & 19021.20 $\pm$ 1902.20 & 122.33 $\pm$ 6.11 & 34.20 $\pm$ 6.04 & 229.91 $\pm$ 6.31 & 11.19 & -3.42 & -0.47 \\
spec-0910-52377-0437 & 201.90927 & -2.05275 & 0.1827 & 6160.90 $\pm$ 616.20 & 23.92 $\pm$ 3.13 & 11.06 $\pm$ 3.28 & 267.54 $\pm$ 12.97 & 11.80 & -2.19 & -0.45 \\
spec-0944-52614-0043 & 155.51952 & 44.86226 & 0.0830 & 1466.43 $\pm$ 2.18 & 31.51 $\pm$ 4.02 & 18.12 $\pm$ 3.89 & 248.77 $\pm$ 6.66 & 11.31 & -3.93 & -0.45 \\
spec-0948-52428-0432 & 159.73491 & 57.87988 & 0.1008 & 958.46 $\pm$ 2.23 & 20.40 $\pm$ 3.84 & 11.08 $\pm$ 3.20 & 210.19 $\pm$ 11.54 & 11.09 & -1.83 & -0.52 \\
spec-0967-52636-0312 & 173.49681 & 49.06205 & 0.0316 & 612.74 $\pm$ 12.92 & 84.72 $\pm$ 12.20 & 72.74 $\pm$ 17.22 & 264.47 $\pm$ 4.86 & 10.95 & -3.78 & -0.47 \\
spec-1322-52791-0425 & 205.35211 & 56.17087 & 0.0346 & 20.51 $\pm$ 0.38 & 14.68 $\pm$ 2.70 & 9.84 $\pm$ 2.49 & 130.30 $\pm$ 18.55 & 10.48 & -0.43 & -0.30 \\
spec-1335-52824-0343 & 239.25073 & 41.51975 & 0.0847 & 616.76 $\pm$ 3.10 & 25.66 $\pm$ 3.07 & 14.58 $\pm$ 2.59 & 138.96 $\pm$ 14.10 & 10.72 & -0.08 & -0.70 \\
spec-1444-53054-0096 & 175.91499 & 46.35569 & 0.1160 & 5220.49 $\pm$ 5.58 & 33.84 $\pm$ 3.99 & 58.53 $\pm$ 3.92 & 271.12 $\pm$ 20.28 & 11.20 & -0.42 & -0.48 \\
spec-1990-53472-0048 & 166.34505 & 30.16154 & 0.0717 & 1636.61 $\pm$ 5.13 & 38.07 $\pm$ 7.22 & 29.56 $\pm$ 7.26 & 263.02 $\pm$ 7.29 & 11.44 & -2.82 & -0.43 \\
spec-2019-53430-0106 & 160.82764 & 31.51838 & 0.0356 & 2191.29 $\pm$ 175.30 & 38.72 $\pm$ 5.36 & 39.36 $\pm$ 8.35 & 198.40 $\pm$ 4.94 & 10.61 & -4.18 & -0.44 \\
spec-2102-54115-0196 & 201.50999 & 36.79981 & 0.0544 & 4166.48 $\pm$ 7.45 & 71.47 $\pm$ 4.21 & 28.39 $\pm$ 3.57 & 188.11 $\pm$ 5.61 & 11.10 & -2.95 & -0.40 \\
spec-2117-54115-0264 & 208.07452 & 31.44625 & 0.0452 & 14362.29 $\pm$ 82.94 & 147.58 $\pm$ 4.80 & 128.25 $\pm$ 4.43 & 205.36 $\pm$ 7.25 & 11.14 & 0.64 & -0.17 \\
spec-2372-53768-0337 & 150.73775 & 19.86467 & 0.1675 & 6014.20 $\pm$ 601.50 & 18.00 $\pm$ 3.53 & 10.32 $\pm$ 3.00 & 225.79 $\pm$ 10.95 & 11.59 & -1.38 & -0.37 \\
spec-2644-54210-0279 & 181.63895 & 22.26045 & 0.0651 & 4236.20 $\pm$ 423.80 & 24.72 $\pm$ 4.52 & 41.77 $\pm$ 6.07 & 226.00 $\pm$ 6.82 & 11.05 & -2.83 & -0.53 \\
\hline
\end{tabular}
\end{table*}
\end{appendix}


\end{document}